\documentclass[runningheads]{llncs}

\usepackage[T1]{fontenc}

\usepackage{graphicx}
\usepackage{stfloats}
\usepackage[most]{tcolorbox}
\usepackage{microtype}
 \usepackage{tabularx}
\newtcolorbox[auto counter, number within=section]{takeaway}[1][]{
  enhanced,
  breakable,
  colback=gray!8,           
  colframe=gray!55,         
  boxrule=0.5pt,
  arc=2.5pt,               
  left=8pt, right=8pt, top=6pt, bottom=6pt,
  fonttitle=\bfseries,
  coltitle=black,
  detach title,            
  #1
}

\usepackage{amsmath,amssymb,amsfonts}

\usepackage{mathtools}
\usepackage{commath}

\usepackage{algorithm}
\usepackage{algpseudocode}
\usepackage{siunitx}

\usepackage{chngcntr}

\AtBeginDocument{%
  \counterwithout{algorithm}{section}%
}

\usepackage{booktabs}

\usepackage{array}
\usepackage{multirow}
\usepackage{makecell}

\newcommand{\semibin}{\textsc{SemiBin}}
\newcommand{\semi}{\textsc{Semi2k}}
\newcommand{\rep}{\textsc{Rep3}}
\newcommand{\sy}{\textsc{SY}}
\newcommand{\spdz}{\textsc{Spdz2k}}

\usepackage[table]{xcolor}
\usepackage{colortbl}

\definecolor{classgray}{RGB}{245,245,245}
\definecolor{classblue}{RGB}{235,245,255}

\usepackage{tikz}
\usetikzlibrary{shapes.geometric, arrows.meta, positioning}

\usepackage[switch]{lineno}

\definecolor{fcgray}{RGB}{74,74,74}
\definecolor{bRec}{RGB}{246,246,243}
\definecolor{bCheap}{RGB}{186,214,193}   
\definecolor{bMod}{RGB}{240,226,166}     
\definecolor{bExp}{RGB}{244,201,155}     
\definecolor{bVexp}{RGB}{229,143,78}     
\definecolor{bInf}{RGB}{197,111,98}      

\newcommand{\sq}{0.62}      
\newcommand{\cellgap}{0.42}

\newcommand{\gridrow}[3]{%
  \foreach \c [count=\ci from 0] in {#3} {%
    \fill[\c, draw=fcgray!40, line width=0.3pt]
      ({#1+\ci*\sq},{#2}) rectangle ({#1+\ci*\sq+\sq},{#2-\sq});}}

\newcommand{\gridcell}[7]{%
  \gridrow{#1}{#2}{#4}\gridrow{#1}{#2-1*\sq}{#5}%
  \gridrow{#1}{#2-2*\sq}{#6}\gridrow{#1}{#2-3*\sq}{#7}}

\newcommand{\gridnames}[3]{%
  \foreach \nm [count=\ci from 0] in {#3} {%
    \node[anchor=south west, rotate=45, font=\tiny\sffamily, text=fcgray, inner sep=1pt]
      at ({#1+\ci*\sq+0.5*\sq-0.05},{#2}) {\nm};}}

\definecolor{cgray}{HTML}{5F5E5A}
\definecolor{cteal}{HTML}{0F6E56}
\definecolor{cpurple}{HTML}{534AB7}
\definecolor{ccoral}{HTML}{993C1D}
\definecolor{cred}{HTML}{791F1F}

\definecolor{fcgray}{HTML}{4A4A47}
\definecolor{bCheap}{HTML}{CDE9D8}\definecolor{bMod}{HTML}{F4E6B6}
\definecolor{bExp}{HTML}{F2CBA6}\definecolor{bVexp}{HTML}{E59B6E}
\definecolor{bInf}{HTML}{D98880}\definecolor{bRec}{HTML}{F2F1EC}

\newcommand{\nm}[1]{#1}

\usepackage{textcomp}
\usepackage{todonotes}

\begin{document}
\modulolinenumbers[1]

\title{PriVELA: Privacy-Preserving Vehicular Location Analytics with Secure Multi-Party Computation}

\titlerunning{PriVELA}

\author{
Nergiz Yuca\inst{1}\orcidID{0000-0002-2964-4673}\textsuperscript{*} \and
Nikolay Matyunin\inst{2}\orcidID{0000-0001-8974-3078} \and
Stefan Katzenbeisser\inst{1}\orcidID{0009-0005-3608-874X}
}

\authorrunning{Yuca et al.}

\institute{
University of Passau, Passau, Germany\\
\email{nergiz.yuca@uni-passau.de}\\
\email{stefan.katzenbeisser@uni-passau.de}\\
\textsuperscript{*}Corresponding author
\and
Honda Research Institute Europe GmbH, Offenbach, Germany\\
\email{nikolay.matyunin@honda-ri.de}
}
%
%
\maketitle              
\begin{abstract}
Vehicular and location-based services rely heavily on trajectory and location data analytics (e.g., ride matching, navigation, and collision avoidance). However, the underlying data is highly privacy-sensitive. Secure Multi-Party Computation (MPC) offers a promising approach for privacy-preserving vehicular data processing. Existing work mainly evaluates MPC-based solutions within a single application setting or fixed trajectory data representation, and lacks a unified performance comparison that reveals how representation choices affect the practicality of MPC for vehicular location analytics. To close this gap, we present PriVELA, a representation-aware benchmarking framework that systematically evaluates various location-based functions across five query classes under three trajectory representations. Our results show that the choice of representation often changes the dominant secure primitive
which determines MPC computation and communication overhead. Based on our findings, we derive
design guidelines for selecting representations, functions, and MPC protocols, providing a
foundation
for building practical privacy-preserving vehicular analytics systems. 
\end{abstract}

\section{Introduction}

The deployment of GPS-enabled devices in vehicles and mobile platforms has led to the widespread collection of trajectory and location data, which is central to many vehicular analytics and location-based services.
 In applications such as
 ride-sharing, navigation, and platooning, many core functionalities can be abstracted as 
 geometric
 relationships over spatial
user mobility data~\cite{Yuca2025ASO}.
Despite broad adoption in intelligent transportation systems, this data remains
privacy-sensitive, containing  fine-grained mobility information that can expose personal routines and enable user profiling. 
In practice,  location-based services typically operate under centralized settings that require users to disclose location data and rely on providers for secure data handling \cite{Oleynikov2022OutsourcingMP}. Consequently, users have limited knowledge of how their data is processed and cannot verify correct handling, while existing studies show that even partial exposure of spatio-temporal points can enable the reconstruction of original trajectories~\cite{Han2024AdversarialRO}. 

 To address these privacy issues, prior work has studied privacy-preserving trajectory analytics using primitives such as Differential Privacy (DP)~\cite{Zhang2023TrajectoryDC}, Homomorphic Encryption (HE), and Secure Multi-Party Computation (MPC)~\cite{Yuca2025ASO}. \textcolor{black}{Among these approaches, we focus on MPC because many
researchers have employed it in privacy-sensitive automotive applications
~\cite{Yuca2025ASO}. However, these studies are typically tied to specific applications and trajectory representations, leaving a gap for a unified framework and motivating our focus on systematically evaluating the practicality of MPC across different representations and protocol choices.}
MPC naturally facilitates a range of location-based services, including ride
matching, navigation, and Point-of-Interest search. However, the practical
deployment of MPC-based trajectory analytics remains challenging, as its cost
depends not only on the protocol and circuit structure, but also on the spatial
data representation.

Existing work studies MPC-based solutions within fixed application domains and data representations, making it difficult to isolate the cost drivers of MPC operations and understand the impact of representation choices.
\textcolor{black}{In practice, designers who control their data collection often have control over how trajectories are stored and indexed. The same raw location points can be projected to planar coordinates, binned to a discrete grid, or map-matched to a road graph. Within a fixed security model, the designer can still control consequential choices of MPC protocol, such as arithmetic versus binary circuit evaluation. Even when the representation and protocol are dictated by application semantics, the relevant problem is establishing whether MPC is feasible at all and at what cost.}

A key challenge is that logically equivalent spatial queries induce fundamentally different secure computation patterns depending on how data is represented. For example, proximity between two locations can be evaluated via Euclidean distance, as a set-membership test over grid cells, or as a shortest-path computation on a road network.
We hypothesize that the combination of trajectory representation and MPC protocol determines the dominant secure computation primitives, and thus shapes overall computational and communication cost.
To systematically investigate this hypothesis, we structure our study around three research questions: 
\texttt{RQ1} (Representation): How does the choice of trajectory representation influence run time and communication overhead of MPC-based location data processing?; 
\texttt{RQ2} (Protocol): How do different MPC protocols and security models affect performance across representations and function classes?; and 
\texttt{RQ3} (Scalability): How does the cost of MPC-based trajectory analytics scale with
input size, with representation-specific parameters, and, in the outsourced deployment, with the number of participating data owners?

\textcolor{black}{To answer these questions}, we present 
\texttt{PriVELA}, the first
representation‑aware benchmarking framework for evaluating the practicality of MPC in vehicular location analytics. Our main contributions are summarized as follows:

\begin{itemize}

\item We introduce \texttt{PriVELA}, the first unified benchmarking framework for privacy-preserving location and trajectory analytics. It systematically formalizes and instantiates representative spatial functions across multiple query classes including point--to--point, point--to--multiple-points, point--to--trajectory, and trajectory--to--trajectory, under three trajectory data representations and in both the multi-party and outsourced deployment
settings.

\item We provide a comprehensive evaluation across function classes, trajectory representations, and MPC protocols, providing a quantitative comparison of their runtime, communication, and scalability trade‑offs that are difficult to capture in application-specific implementations.
\item Based on the evaluation results, we derive actionable insights for selecting representations, functions, and MPC protocols based on application semantics and performance constraints, enabling more informed design of 
privacy-preserving vehicular analytics systems.
\end{itemize}

\section{Related Work}

Privacy-preserving trajectory analytics has been studied using cryptographic and privacy-enhancing techniques such as MPC~\cite{Yuca2025ASO}, Homomorphic Encryption (HE)~\cite{sun2020}, and Differential Privacy (DP)~\cite{dpsurvey}. These approaches support common spatial tasks, including proximity testing, distance computation, ride matching, and point-of-interest queries, with varying trade-offs in accuracy, leakage, and performance. Importantly, the same application-level query can be implemented under different trajectory representations, inducing distinct operations such as Euclidean distance computation, equality checks over discretized grids, or shortest-path evaluation on road networks.

Planar-coordinate approaches project geographic data into a metric space, enabling proximity queries via Euclidean distance under secure computation. Prior work includes secure two-party protocols for distance computation and proximity testing~\cite{Sedenka2014PrivacypreservingDC}, ride-matching frameworks using homomorphic encryption (e.g., ORide~\cite{Pham2017ORideAP}), and MPC-based protocols that outsource preprocessing for secure proximity evaluation~\cite{Oleynikov2022OutsourcingMP}. A complementary line designs specialized protocols for radius-based matching:
fuzzy private set intersection returns nearby points without relying on generic circuits
or FHE~\cite{van2024fuzzy}.

Grid-based approaches discretize locations into cells, reducing proximity queries to equality or set-membership tests. Prior work includes frameworks based on private equality testing and private set intersection~\cite{Narayanan2011LocationPV},
actively secure protocols 
for cell comparison~\cite{Nielsen2012LocationPV}, as well as applications to secure ride matching and spatial crowdsourcing using grid partitioning~\cite{Luo2023P2RidePA,Zhang2021ADL}.

Road-network-based approaches model locations and routes as graph structures, enabling privacy-preserving queries such as shortest-path computation and trajectory matching. Prior work includes protocols combining graph preprocessing with PIR, oblivious transfer (OT), and
MPC for private navigation~\cite{2016PrivacyPreservingSP}, MPC-based frameworks for endpoint proximity and trajectory overlap 
\cite{Hallgren2017PrivatePoolPR,Pagnin2019TOPPoolTO}, and ride-matching schemes based on secure shortest-path 
evaluation~\cite{Yu2022EfficientAP}.

Another line of work focuses on improving the practicality of MPC through protocol and system-level optimizations. Frameworks such as MP-SPDZ~\cite{mpspdz} provide a unified interface supporting multiple protocols and security models, while ABY~\cite{Demmler2015ABYA} demonstrates how switching between arithmetic, boolean, and garbled-circuit representations can improve efficiency. Broader system-level perspectives are provided by surveys of general-purpose MPC frameworks and compilers~\cite{Hastings2019SoKGP}. At the application level, MOZAIK~\cite{van2026mozaik} combines MPC and FHE and proposes end-to-end privacy-preserving data collection and analysis platform. While these works take important steps toward systematic evaluation and optimization of MPC, they are not tailored to location-based analytics and do not capture the impact of spatial data representations on MPC performance.

Despite extensive work on privacy-preserving spatial analytics, existing approaches are typically evaluated under a fixed spatial representation and application setting. As a result, it remains difficult to disentangle the impact of MPC protocol choice, function semantics, and data representation on performance. In particular, prior work lacks a systematic comparison of equivalent spatial primitives across multiple location and trajectory representations. In contrast, \texttt{PriVELA} examines the impact of spatial representation by implementing spatial primitives across planar, grid-based, and road-network representations within a unified MPC framework, enabling direct comparison of how representation choices influence computation patterns and overall practicality.

\section{\texttt{PriVELA} Framework: Spatial Function Taxonomy and Trajectory Representation}
In this section, we present the function taxonomy and then introduce the
trajectory data representations used in \texttt{PriVELA}. The functions in
Table~\ref{tab:all_functions} are selected based on common spatial primitives
identified in a recent survey~\cite{Yuca2025ASO} and related location-based
service literature. Each function is grounded in at least one representative
automotive use case documented in prior work, as listed in the table.
We organize the functions into five benchmark classes according to their
dominant input structure and aggregation pattern.

\begin{table}[!htbp]
\centering
\setlength{\tabcolsep}{5pt}
\renewcommand{\arraystretch}{1.12}

\caption{\textcolor{black}{Spatial function primitives used in PriVELA, grouped into PTSP, PTMP,
PT, TT, and AGG.
Locations $p,p_1,p_2,p_A,p_B\in\mathcal{P}$ belong to the
representation-dependent location domain $\mathcal{P}$, with distance function
$d(\cdot,\cdot)$.
A trajectory $T=\langle x_1,\ldots,x_n\rangle$ is a temporally ordered sequence;
for two trajectories, $T_A=\langle a_i\rangle$ and $T_B=\langle b_j\rangle$.
For time-aware functions, $t_i$ denotes the timestamp of $x_i$.
$\mathcal{Q}=\{q_1,\ldots,q_m\}\subseteq\mathcal{P}$ denotes candidate locations,
$\mathcal{Z}\subseteq\mathcal{P}$ a public geofence, and
$\mathcal{W}\subseteq\mathcal{P}$ a public waypoint set.
$M(a,b)\in\{0,1\}$ denotes a representation-dependent location match, and
$M_R(a,b)\in\{0,1\}$ a representation-dependent proximity match.
$N$ denotes the number of data owners, $\phi(T_i)$ a scalar feature derived
from trajectory $T_i$, and $R$, $k$, and $\delta$ are public query parameters.}}

\label{tab:all_functions}

\resizebox{\textwidth}{!}{%
\begin{tabular}{@{}
>{\raggedright\arraybackslash}p{2.4cm}
>{\raggedright\arraybackslash}p{6.3cm}
>{\raggedright\arraybackslash}p{4.5cm}
>{\raggedright\arraybackslash}p{1.2cm}
>{\raggedright\arraybackslash}p{4.5cm}
@{}}

\toprule
\textbf{Function} &
\textbf{Logical definition (summary)} &
\textbf{\makecell[l]{Representative automotive\\ use cases}} &
\textbf{\makecell[l]{Related\\use cases}} &
\textbf{Query interpretation} \\
\midrule

\multicolumn{5}{@{}l}{\cellcolor{classblue}\textbf{Point--to--Single--Point (\texttt{PTSP})}} \\
\addlinespace[2pt]

$\mathrm{IsInRadius}$ &
$f_{\mathrm{rad}}(p_1,p_2\mid R)=1$ iff $d(p_1,p_2)\le R$ &
Collision avoidance; Cruise control; Platooning control &
\cite{Narayanan2011LocationPV,Hallgren2017PrivatePoolPR} &
\emph{Are the two locations within distance threshold $R$?} \\

$\mathrm{IsCloser}$ &
$f_{\mathrm{cmp}}(p,p_A,p_B)=1$ iff $d(p,p_A)<d(p,p_B)$ &
Rider dispatch optimization; POI search; Localization &
\cite{Hussain2016PrivacyPL,Li2023APR} &
\emph{Is point closer to A than to B?} \\

$\mathrm{Distance}$ &
$f_{\mathrm{dist}}(p_1,p_2)=d(p_1,p_2)$ &
ETA estimation;
Geofencing for Service Zones &
\cite{Yu2022EfficientAP,Yu2020HailTC} &
\emph{How far is point from target location?} \\

\midrule

\multicolumn{5}{@{}l}{\cellcolor{classblue}\textbf{Point--to--Multiple--Point (\texttt{PTMP})}} \\
\addlinespace[2pt]

$\mathrm{ArgMinDist}$ &
$f_{\mathrm{NN}}(p,\mathcal{Q})=q_{i^\star}$, where
$i^\star\in\arg\min_{1\le i\le m} d(p,q_i)$ &
Closest driver dispatch; Nearest charging station selection &
\cite{Maciejewski2016AnAA,Yu2022EfficientAP} &
\emph{Which candidate is closest to $p$?} \\

$\mathrm{IsInRadius}$ &
$f_{\exists}(p,\mathcal{Q}\mid R)=1$ iff
$\exists i: d(p,q_i)\le R$ &
Driver within pickup radius; Reachable charger in range &
\cite{Hallgren2017PrivatePoolPR,Pagnin2019TOPPoolTO} &
\emph{Is there at least one candidate within distance threshold $R$?} \\

$\mathrm{CountInRadius}$ &
$f_{\#}(p,\mathcal{Q}\mid R)
=\left|\{q_i\in\mathcal{Q}:d(p,q_i)\le R\}\right|$ &
Nearby driver supply count; Local vehicle density &
\cite{Xia2025ResearchOO,Tiwari2025RidehailingVD} &
\emph{How many candidates are within distance threshold $R$?} \\

$\mathrm{Top\text{-}k}$ &
$f_{\mathrm{topk}}(p,\mathcal{Q}\mid k)=\{q_i:|\{j:d(p,q_j)<d(p,q_i)\}|<k\}$ &
k-closest drivers shortlist; k-nearest charging stations &
\cite{Wang2024OptimalPO,Tan2024ElectricVC} &
\emph{Which are the $k$ closest candidates to $p$?} \\

\midrule

\multicolumn{5}{@{}l}{\cellcolor{classblue}\textbf{Point--to--Trajectory (\texttt{PT})}} \\
\addlinespace[2pt]

$\mathrm{DwellTime}$ &
$f_{\mathrm{dwell}}(p,T\mid R,\delta)
=\sum_{[i,j]\in\mathcal{S}}(t_j-t_i)$,
where $\mathcal{S}$ contains the maximal intervals satisfying
$d(p,x_h)\le R$ for all $h\in[i,j]$ and $t_j-t_i\ge\delta$ &
Stay-point detection; Dwell-time analysis; Behavior monitoring &
\cite{Li2008MiningUS} &
\emph{How long did the vehicle remain within threshold $R$ of $p$
for at least $\delta$ time?} \\

$\mathrm{EntryCount}$ &
$f_{\mathrm{entry}}(T,\mathcal{Z})
=\left|\{i:1\le i<n,\,
x_i\notin\mathcal{Z}\land x_{i+1}\in\mathcal{Z}\}\right|$ &
Geofence entry monitoring; Zone transition analysis &
\cite{Bsch2018AnEP} &
\emph{How many times did the trajectory enter the geofence?} \\

$\mathrm{IsCloser}$ &
$f_{\mathrm{cmp}}(p,T_A,T_B)=1$ iff
$\min_i d(p,a_i)<\min_j d(p,b_j)$ &
Route option comparison; Pickup route selection &
\cite{Hallgren2017PrivatePoolPR,Pagnin2019TOPPoolTO} &
\emph{Does $T_A$ pass closer to $p$ than $T_B$?} \\

\midrule

\multicolumn{5}{@{}l}{\cellcolor{classblue}\textbf{Trajectory--to--Trajectory (\texttt{TT})}} \\
\addlinespace[2pt]

$\mathrm{Endpoints}$ &
$f_{\mathrm{end}}(T_A,T_B)=1$ iff
$a_1=b_1\land a_{|T_A|}=b_{|T_B|}$ &
Ride-sharing &
\cite{Pham2017ORideAP} &
\emph{Do the two trajectories have the same start and end locations?} \\

$\mathrm{IsInRadius}$ &
$f_{\exists}(T_A,T_B\mid R)=1$ iff
$\exists i,j:d(a_i,b_j)\le R$ &
Inter-vehicle proximity detection &
\cite{Ding2015UnderstandingAM} &
\emph{Do the trajectories contain a pair of samples within distance threshold $R$?} \\

$\mathrm{CountInZone}$ &
$f_{\mathrm{cz}}(\mathcal{Z},\mathcal{Q})
=\left|\{q_i\in\mathcal{Q}:q_i\in\mathcal{Z}\}\right|$ &
Pick-up zone occupancy; geofencing enforcement; balancing of service zones &
\cite{Arnesen2021GeofencingTE} &
\emph{How many locations in $\mathcal{Q}$ lie inside the selected zone?} \\

$\mathrm{CommonPOIs}$ &
$f_{\mathrm{cp}}(T_A,T_B,\mathcal{W})
=\left|\{w\in\mathcal{W} :
(\exists i:M(a_i,w))\land(\exists j:M(b_j,w))\}\right|$,
where $\mathcal{W}\subseteq\mathcal{P}$ is a public waypoint set &
POI analysis and planning; shared waypoints across two trips &
\cite{Karmakar2024QuickPoolPR,Pagnin2019TOPPoolTO} &
\emph{How many public waypoints are visited by both trajectories?} \\

$\mathrm{CountClose}$ &
$f_{\#}(T_A,T_B\mid R)
=\left|\{(i,j):d(a_i,b_j)\le R\}\right|$ &
Interaction frequency analysis; traffic density estimation &
\cite{Weibull2024GeofencingTP} &
\emph{How many cross-trajectory sample pairs are within distance threshold $R$?} \\

$\mathrm{LCSS}$ &
\makecell[l]{
$L_{ij}=L_{i-1,j-1}+1$ if $M(a_i,b_j)=1$,\\
else $\max(L_{i-1,j},L_{i,j-1})$; $L_{i0}=L_{0j}=0$
} &
Route similarity; carpooling feasibility &
\cite{Pagnin2019TOPPoolTO,Ketabi2018PlayingWM} &
\emph{What is the length of the longest matching subsequence of the two trajectories?} \\

$\mathrm{Jaccard}$ &
$f_{\mathrm{Jac}}(T_A,T_B)
=\dfrac{m_A+m_B}{|T_A|+|T_B|}$,
where
$m_A=|\{i:\exists j,\ M_R(a_i,b_j)=1\}|$
and $m_B=|\{j:\exists i,\ M_R(a_i,b_j)=1\}|$ &
Coarse route similarity using visited regions; group formation over grid cells &
\cite{Dorosti2024MeasuringTS,Grnerup2015PrivacyPreservingMO} &
\emph{How much do the two trajectories overlap in visited regions?} \\
\midrule
\multicolumn{5}{@{}l}{\cellcolor{classblue}\textbf{Aggregate over Trajectories (\texttt{AGG})}} \\
\addlinespace[2pt]

$\mathrm{AggStats}$ &
$\bigl(N,\mu,\sigma^2,\min_i y_i,\max_i y_i\bigr)$ over
$y_i=\phi(T_i)$, $i=1,\ldots,N$ &
Fleet statistics (distances, fuel use);
Fed.Learning aggregation &
\cite{byun2024secure,prorok2017privacy} &
\emph{What are the statistics of this feature across the fleet?} \\

$\mathrm{AggHeatmap}$ &
$\mathrm{heat}_j=\sum_{i=1}^{N} c_{ij}$
for candidate cells $g_j$,
where $c_{ij}$ is owner $i$'s locally derived count for cell $g_j$ &
Congestion / demand detection; charging stations placement &
\cite{lobner2023privacy} &
\emph{How many visits are aggregated in each candidate cell?} \\

$\mathrm{AggCountInRadius}$ &
$\bigl|\{i: d(p,\ell_i)\le R\}\bigr|$ over $N$ owner locations $\ell_i$ and a
public query point $p$ &
Vehicle supply-demand density &
\cite{Xia2025ResearchOO,Tiwari2025RidehailingVD} &
\emph{How many of the $N$ owners are within $R$ of the query?} \\

$\mathrm{AggCountClose}$ &
$\bigl|\{(i,j): i<j,\ d(\ell_i,\ell_j)\le R\}\bigr|$ over $N$ owner locations &
Fleet clustering; ride-pooling across owners &
\cite{Hallgren2017PrivatePoolPR,Pagnin2019TOPPoolTO} &
\emph{How many owner pairs lie within $R$ of each other?} \\

\bottomrule
\end{tabular}
}
\end{table}

\paragraph{Point--to--Single--Point (\texttt{PTSP}) Functions.}

\texttt{PTSP} functions capture pairwise spatial relations between two points, such as proximity, relative closeness, and distance. We consider three representative variants: IsInRadius, which checks whether $d(p_1,p_2) \leq R$; IsCloser, which compares two distances; and Distance, which returns the metric distance value between two points.

\paragraph{Point--to--Multiple--Point (\texttt{PTMP}) Functions.}

\texttt{PTMP} functions extend pairwise relations to one-to-many settings. We consider representative variants including ArgMinDist for nearest-neighbor selection, IsInRadius and CountInRadius for existence and aggregation queries within a given radius, and Top-k for retrieving the $k$ closest candidates.

\textcolor{black}{\paragraph{Point--to--Trajectory (\texttt{PT}) Functions.}
\texttt{PT} functions involve an ordered trajectory and a spatial reference,
while preserving the ordering of trajectory samples. \texttt{DwellTime}
measures the duration of qualifying visits within a proximity threshold of a
location, \texttt{EntryCount} counts outside-to-inside transitions into a
geofence, and \texttt{IsCloser} compares two trajectories according to their
minimum distance from a query location.}

\paragraph{Trajectory--to--Trajectory (\texttt{TT}) Functions.}
\texttt{TT} functions operate on pairs of trajectories, enabling comparison of paths and their spatial relationships. We consider several representative functions, including Endpoints for structural matching, IsInRadius and CountClose for proximity-based interactions, CountInZone and CommonPOIs for region-based and shared-location aggregation, and LCSS and Jaccard for trajectory similarity.

\textcolor{black}{
\paragraph{Aggregate over Trajectories (\texttt{AGG}) Functions.}
Finally, \texttt{AGG} functions aggregate and provide statistics over a \emph{set} of trajectories.
Unlike the two-party \texttt{PTSP}, \texttt{PTMP}, \texttt{PT}, and \texttt{TT} function classes,
\texttt{AGG} functions are inherently multi-client and are therefore evaluated in the
outsourced setting (see Sections~\ref{sec:threat-model} and \ref{ssec:outsource}).
}
\textcolor{black}{
AggStats implements basic statistics, namely count, mean, variance, min, and max, for a given scalar feature (such as trip distance, or charge consumption). This feature value can be precomputed locally by each vehicle. Similarly, AggHeatmap computes per-cell density of a given feature. AggCountInRadius and AggCountClose compute owner density and pairwise proximity counts, as examples of multi-client generalizations of the corresponding \texttt{PTMP} and \texttt{TT} functions.}

While these functions share similar high-level semantics across applications, their implementation under MPC depends on how trajectory data is represented. The same logical query can induce fundamentally different secure computation patterns, leading to different computational costs.

\subsection{Vehicular Trajectory Data Representation}
\label{sec:representations}

\begin{figure}[t]
  \centering
  \includegraphics[width=0.9\linewidth]{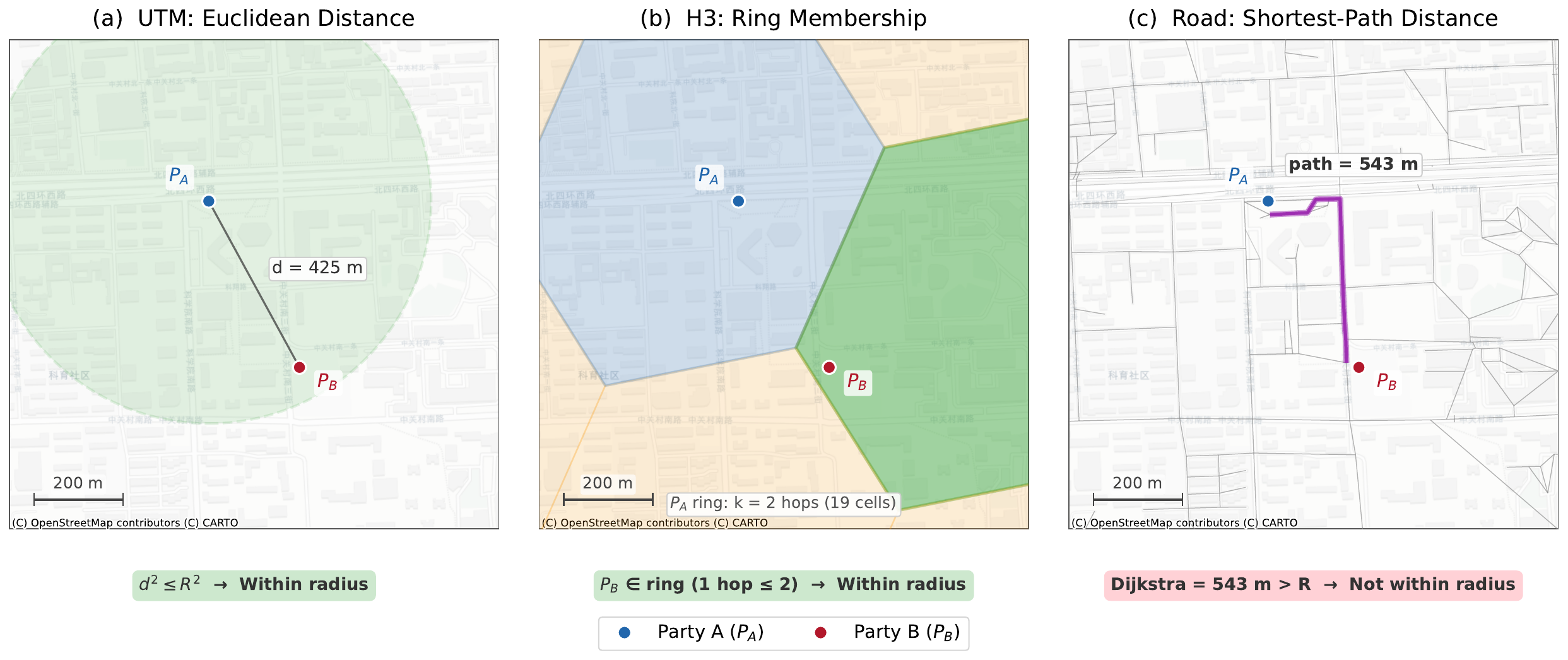}
  \caption{The figure shows how IsInRadius function produces different outcomes for the same pair of GeoLife users located at points $P_A$ and $P_B$
  depending on the data representation.
  \textbf{(a)}~UTM: the Euclidean distance (${\approx}\,425$\,m) satisfies $d^2 \leq R^2$, returning \emph{within}.
 \textbf{(b)}~H3 (resolution~8): $P_B$'s cell lies within $P_A$'s $k{=}2$ hop ring
(19~cells, covering ${\approx}\,922$\,m), returning \emph{within}.
  \textbf{(c)}~Road network: the shortest path via Dijkstra is 543\,m $> R = 500$\,m, returning \textit{not within}.}
  \label{fig:ptsp-is-within-radius}
\end{figure}

We consider three trajectory representations and illustrate how IsInRadius (PTSP) is implemented under each, highlighting how the same query is processed differently (Figure~\ref{fig:ptsp-is-within-radius}). A trajectory is an ordered sequence of spatio-temporal points $T=(p_1,\ldots,p_m)$, where each $p=(x,y,t)$ denotes location and time. In practice, points are typically GPS coordinates. Trajectories can be represented as planar coordinates, hexagonal grids, or road-network graphs. In Appendix~\ref{sec:appendix-accuracy}, we additionally illustrate how representation choice affects a function’s result.

\subsubsection{Planar Coordinate Representation (UTM).}

Planar coordinate representations convert geographic locations
on the Earth’s surface
into two-dimensional Cartesian coordinates by projecting curved spatial data onto a plane, allowing
distances to be evaluated using standard Euclidean geometry.  Universal Transverse Mercator (UTM) is a widely used planar projection system that divides the Earth’s surface into 60 longitudinal zones, each spanning 6 degrees of longitude. Within each zone, locations are represented using a two-dimensional coordinate system defined by northing and easting values measured in meters. This local projection structure reduces distortion within each zone and enables efficient metric distance computation~\cite{Sedenka2014PrivacypreservingDC}. As an example, IsInRadius under UTM reduces to simple arithmetic operations with a small number of secure
multiplications and comparisons (see Appendix~\ref{sec:appendix-algorithms}, Algorithm~\ref{algutm}).

\subsubsection{Grid-Based Representations.}

Hexagonal spatial indexing systems provide a structured way to discretize geographic space into regular cells. Among existing approaches, we focus on the Uber H3 indexing system~\cite{Brodsky2018H3}. H3 represents the Earth using a gnomonic projection centered on the faces of an icosahedron, resulting in a discrete global grid of hexagonal cells. The H3 system supports 16 resolutions, where the resolution parameter determines the spatial granularity of the grid. As the resolution increases, the average area and edge length of hexagonal cells decrease, while the number of indexed cells increases. For example, at resolution 0, hexagons have an average area of approximately $4.25 \times 10^{6}$ km$^2$, whereas at resolution 9, the average area decreases to approximately $0.105$ km$^2$~\cite{hexa}. In the H3 representation, proximity is defined using a public hop radius $D$, which denotes the maximum grid distance between grid cells. A radius of $D$ includes all cells within $D$ hexagonal rings around a central cell. The number of cells in this region grows as $1 + 3D(D+1)$, increasing quadratically with $D$. Under this representation, proximity queries reduce to set-membership tests. Accordingly, a party first pre-computes the H3 disk, i.e., all cell identifiers within $D$ hops of its location, and then secret-shares the resulting set $[c_1],\dots,[c_M]$ along with its size $[K]$ (Appendix~\ref{sec:appendix-algorithms}, Algorithm~\ref{algh3}).

\subsubsection{Road-Network Representations}

A road network can be represented as a directed graph $G = (V, E)$, where each vertex $v \in V$ denotes a road intersection or end point, and each edge $e \in E$ represents a road segment connecting two vertices. A path $R$ in a road network is obtained by mapping a raw trajectory $T$ onto the ordered sequence of connected edges in the graph~\cite{Feng2016ASO}. 
Formally, a raw trajectory $T = (p_1,\ldots,p_m)$ can be represented in the road network domain by the edge sequence $ R = \langle e_1,\ldots,e_k\rangle , $ where each edge $e_i$ belongs to the road network $G = (V,E)$, the edges are distinct ($e_i \neq e_j$ for $i \neq j$), and consecutive edges satisfy $ \mathrm{end}(e_i) = \mathrm{start}(e_{i+1})$ for all $1 \le i < k$. Under the road network, each location is mapped to a graph vertex via map
matching. The public graph $G = (V, E)$ is provided as an adjacency
matrix~${W} \in \mathbb{Z}^{n \times n}$.
Party~$A$ and Party~$B$ each secret-shares their node index (see Appendix~\ref{sec:appendix-algorithms}, Algorithm~\ref{algroad}).

\textcolor{black}{\paragraph{Implementation Choices.} The implementations used in PriVELA are specific benchmark
choices; alternative MPC implementations may have different costs. For
\texttt{IsInRadius}, we use squared-distance comparison for UTM because
comparing $d^2$ with $R^2$ avoids a secure square root, H3 disk membership
because the disk represents all cells within the public hop radius, and
shuffled Dijkstra for Road to compute shortest-path distance directly from
the public graph. Other secure shortest-path implementations exist, e.g.,
Dijkstra with oblivious priority queues~\cite{keller2014efficient}; for
some Road TT functions, we instead use a precomputed all-pairs distance
matrix with oblivious lookup. The reported costs therefore refer to the
implementations evaluated in this work.}

\textcolor{black}{\paragraph{Secure Computation Patterns.}
Although the functions in Table~\ref{tab:all_functions} are defined at the
application level, their MPC implementations depend on the spatial
representation. UTM primarily uses squared-distance arithmetic and
comparisons, H3 uses equality and membership scans over cell identifiers, and
Road functions use graph computation, identifier equality, or oblivious
distance lookups depending on the function. 
Appendix~\ref{sec:appendix-patterns} provides the complete
representation-specific computation patterns and implementation details.}

\section{Experimental Setup}

All experiments were conducted on three CX43 machines from Hetzner, \textcolor{black}{a European cloud provider},
with 4~vCPUs and 16\,GB RAM each, running Ubuntu 24.04, and connected via a virtual private network within the EU zone,
with a measured round-trip time of $\approx$3.5\,ms and
$\approx$1\,Gbps bandwidth. \textcolor{black}{We report wall-clock time (split into online and offline phases) together with
total communication in megabytes. Wall-clock time captures end-to-end deployment cost, including the network round-trips that often dominate interactive \textcolor{black}{MPC but are not reflected in gate
or round counts}; this makes it the appropriate metric for a practicality study. Its drawback is hardware and network dependence, so absolute timings do not transfer directly to other environments. We therefore pair it with communication volume, which is independent of hardware and network. To execute MPC programs with various protocols, we rely on the MP-SPDZ framework (version 0.4.0)~\cite{mpspdz}. 
The \texttt{PriVELA} implementation and accompanying code artifacts are publicly available at \url{https://github.com/nergiz-ue/PriVELA} to support reproducibility and further development of the framework. Appendix~\ref{sec:appendix-artifact} provides an overview of the code structure and usage.}

\paragraph{MPC Protocols.}
We evaluate the function groups using five MPC protocols. \textcolor{black}{We select the arithmetic protocols to cover semi-honest
and malicious security under both dishonest- and honest-majority assumptions
while keeping the computation domain $\mathbb{Z}_{2^k}$ fixed. This gives one semi-honest/malicious pair in each
setting: \semi{} versus \spdz{} and \rep{} versus
\sy{}, while cross-family comparisons reflect different deployment
assumptions. We additionally evaluate \semibin{} on selected binary circuits
to study equality- and membership-heavy computations.}
\texttt{\semi{}} is a semi-honest protocol based on OT-generated Beaver triples over $\mathbb{Z}_{2^k}$. 
It operates in the dishonest-majority setting with two or more parties~\cite{mpspdz}. 
\texttt{\spdz{}} is a maliciously secure variant for $\ge2$ parties in the dishonest-majority setting that additionally combines OT-based preprocessing with MAC-based integrity checks~\cite{mpspdz}.
\texttt{\rep{}} (replicated ring protocol) uses three-party replicated secret sharing over $\mathbb{Z}_{2^k}$ in the honest-majority setting, avoiding OT or homomorphic encryption entirely~\cite{araki2016high}.  SY-Rep-Ring (\texttt{\sy{}}) is a maliciously secure variant that adds SPDZ-style 
MACs in the three-party replicated ring setting~\cite{Chida2018FastLH,Abspoel2019AnEP}.
Finally, we selectively apply \texttt{\semibin{}}, a semi-honest protocol that operates over binary circuits, based on bit-wise Beaver triples using OT without malicious security.

\textcolor{black}{
All coordinates and identifiers are encoded as integers (\texttt{sint}) over a
ring $\mathbb{Z}_{2^k}$. 
Arithmetic UTM coordinates are scaled to millimeters
($\times 10^3$), giving $\sim$30-bit operands and $\sim$60-bit squared
distances, while binary variants keep
$16$--$32$ bits; H3 cell identifiers are $64$-bit and road identifiers
$48$-bit. Non-integer computation is handled with fixed-point arithmetic (\texttt{sfix}, $f = 16$). 
}

\begin{figure}[t!]
  \centering
  \includegraphics[width=0.8\linewidth]{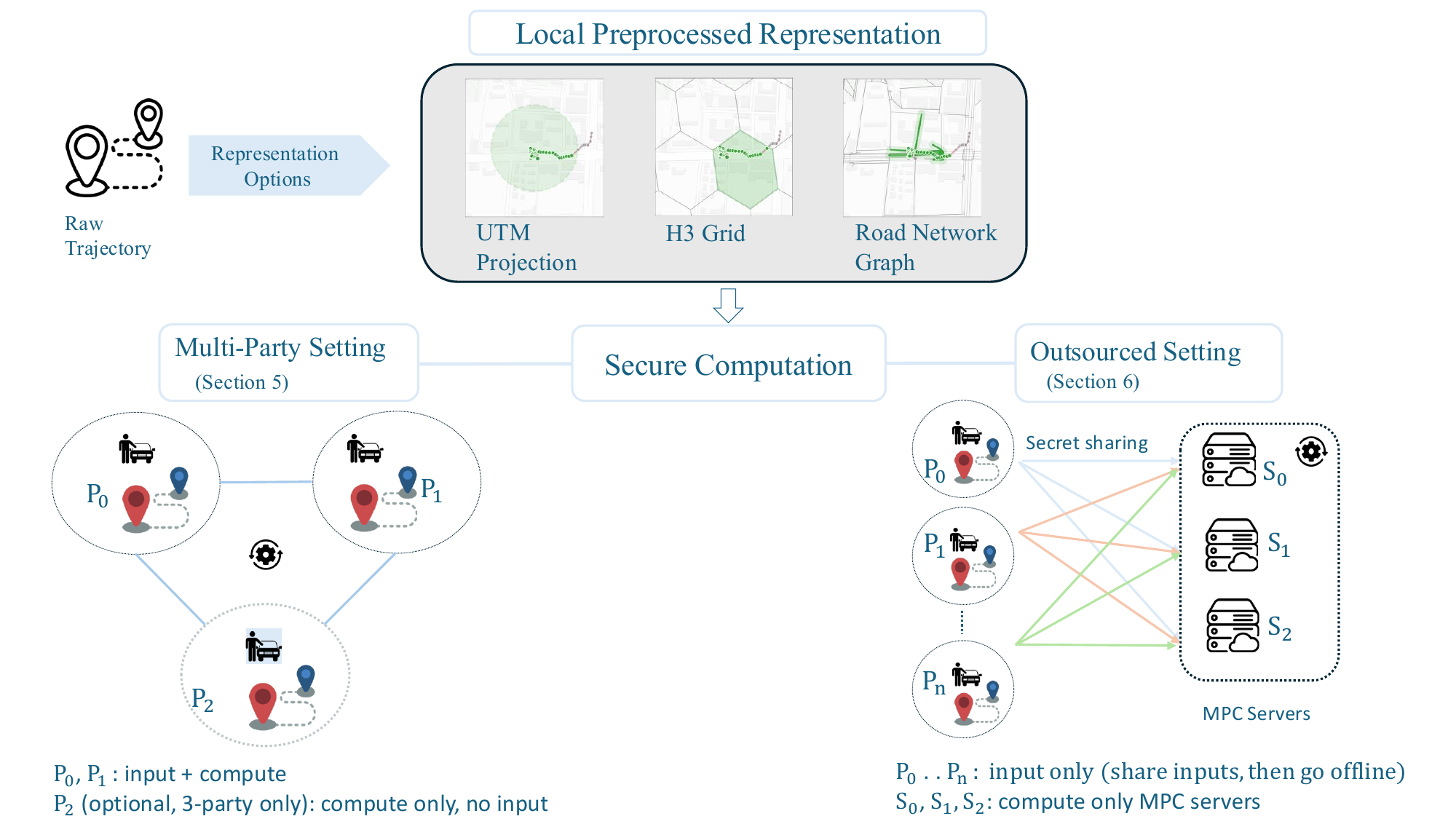}
  \caption{System model. A raw trajectory is first preprocessed
  locally by each party into one of three representations
  (UTM projection, hex-grid indexing, or road map-matching); the chosen
  representation can be evaluated under one of two MPC deployment models.
}
  \label{fig:system-model}
\end{figure}

\textcolor{black}{
\paragraph{Threat and System Model.}
\label{sec:threat-model}
We consider two deployment models (Figure~\ref{fig:system-model}): a \emph{multi-party} setting, in which the data owners
themselves act as the compute parties, and an \emph{outsourced} setting,
in which the owners delegate to a set of non-colluding servers. In
both, mutually distrusting data owners hold private inputs.
These inputs are
secret-shared and jointly evaluated to compute a function
$f(x_0, x_1; \theta) \rightarrow y$, where $\theta$ denotes public
parameters. We instantiate each protocol at the minimal party count for
its security model. In the two-party (non-outsourced) setting, the data
owners act as the compute parties running \texttt{\semi{}}
(semi-honest) or \texttt{\spdz{}} (malicious) protocols. The replicated protocols
(\texttt{\rep{}}, \texttt{\sy{}}) require three parties by design; since our benchmarks involve two data owners, the third party runs as a compute-only party without contributing an input of its own.
In the outsourced setting, the data owners do not compute among themselves; instead, any number of owners secret-share their data to the set of computing parties. Each owner sends its shares
once and may then go offline~\cite{kamara2011outsourcing,jakobsen2014framework}.} \textcolor{black}{
In the evaluated outsourced \texttt{AGG} benchmarks, outputs are opened to
all computing parties, including the compute-only third party for the
replicated protocols. Depending on the deployment, output can instead be
restricted to a designated computing party using
\texttt{reveal\_to(player)}, or securely delivered to external clients using
\texttt{reveal\_to\_clients}. The choice of output recipient is therefore a
deployment decision.}

\textcolor{black}{The evaluated protocols rely on different corruption
assumptions.
Semi2k and Spdz2k operate in the two-party dishonest-majority setting, whereas
Rep3 and SY use three-party honest-majority security. Thus, Semi2k versus
Spdz2k and Rep3 versus SY isolate the added cost of malicious security within
the same majority setting, while cross-family comparisons also change the
corruption and deployment assumptions. In our two-owner benchmarks, the third
party required by Rep3 and SY is compute-only and provides no private input.
It is still subject to the $t=1$ corruption threshold and may itself be the
single corrupted party; if an input owner is corrupted, the compute-only party
must not collude with it, since two corruptions violate the honest-majority
assumption. This non-collusion requirement is therefore a stronger deployment
assumption than in the two-party dishonest-majority setting.}

We consider an adversary that corrupts compute parties up to each
protocol's corruption threshold. In the semi-honest model, parties follow
the protocol but may attempt to infer additional information from the
execution; in the malicious model, parties may deviate arbitrarily from
the protocol specification. The same threshold governs both deployment
models, but over different parties: in the multi-party setting it bounds
the corrupted data owners acting as compute parties, while in the
outsourced setting it bounds the corrupted compute servers.
We require that these servers do not collude beyond that
threshold.

We make no additional trust assumptions for the offline phase:
in particular, we assume no trusted dealer for preprocessing. MP-SPDZ~\cite{mpspdz}
provides a separate dealer model, in which a dedicated non-colluding party
supplies all correlated randomness, such as multiplication triples. In our
configurations, the compute parties generate their own preprocessing: the
dishonest-majority protocols (\texttt{\semi{}}, \texttt{\spdz{}}) produce
OT-based Beaver triples, which accounts for the offline cost we report,
while the honest-majority protocols (\texttt{\rep{}}, \texttt{\sy{}}) obtain
the randomness they need from replicated sharing and therefore incur
substantially lower offline cost. Using standard MP-SPDZ primitives, the
underlying protocols' security guarantees apply directly to all functions.
To compare representations and protocols fairly, we run the same circuits
under multiple protocols and security models in identical conditions.
MP-SPDZ is well-suited to this: it compiles a single source program to all
five protocols we study (\texttt{\semi{}}, \texttt{\spdz{}}, \texttt{\rep{}},
\texttt{\sy{}}, and the binary-circuit \texttt{\semibin{}}), spanning two-
and three-party and both semi-honest and malicious settings. Specialized
frameworks such as ABY2.0~\cite{patra2021aby2} optimize the online phase of
two-party computation, but are limited to two parties in the semi-honest
setting, and do not offer the range of protocols and security models that our 
representation-versus-protocol comparison needs.

We assume no collusion beyond each protocol's corruption threshold; in
particular, our honest-majority configurations hold provided at most one of
the three parties is corrupted, including the compute-only party above, and
we exclude side-channel, traffic-analysis, and endpoint-compromise attacks.  The protocols do not, by themselves, prevent a malicious data owner from
submitting a well-formed but untruthful trajectory; guaranteeing input
validity is orthogonal to the secure-evaluation problem and would require
input-verification primitives such as zero-knowledge proofs, which we leave
as future work.

\textcolor{black}{Except for explicitly stated intermediate reveals, inputs and intermediate
values remain secret-shared throughout execution, and the final output $y$
is revealed to the designated recipient. In the Road-network Dijkstra
implementation, the permuted source index and the current-node index selected
in each iteration are additionally revealed in the permuted index space.}
Public
information includes query parameters such as proximity radii and aggregation
thresholds, and representation-dependent auxiliary structures: H3 resolution
and disk geometry for grid-based queries, and the road-network adjacency
matrix $W \in \mathbb{Z}^{n \times n}$ for graph-based queries; making the
road graph public is a standard assumption in privacy-preserving
navigation~\cite{Ehrmanntraut2025GoingFP}.

\paragraph{Dataset.}

\textcolor{black}{
We use trajectory data from the GeoLife dataset~\cite{zheng2011geolife}, which provides real-world GPS traces of human mobility collected from 182 individuals in Beijing over more than five years. The dataset contains 17{,}621 trajectories covering approximately 1.2 million km and over 48{,}000 hours, where each trajectory is a sequence of time-stamped latitude, longitude, and altitude points. 
Trajectories are filtered to a Beijing bounding box ($39.5\text{--}41.0$\textdegree N, $115.5\text{--}117.0$\textdegree E), removing rows with zero or missing coordinates, and segmenting trajectories at temporal gaps exceeding 10 minutes.
}

\paragraph{Preprocessing.}
\label{sec:dataset}

\textcolor{black}{
We represent each GeoLife trajectory in three forms within a common
spatial scope: a $20\,\text{km}\times40\,\text{km}$ bounding box
($800\,\text{km}^2$) in UTM zone~50\,N (EPSG:32650, Beijing). First, GPS
coordinates %
are converted to UTM (zone~50\,N), yielding metric $(x,y)$
coordinates; after zone filtering and clipping to the bounding box, the
shared point set used by every representation contains $7{,}035$
trajectories and $8{,}884{,}113$ GPS points. Second, each point is
mapped to an H3 cell at resolution~8 (edge length $\approx 461\,\text{m}$);
within the bounding box this yields $1{,}524$ cells with a measured
mean area of $0.525\,\text{km}^2$ at Beijing's latitude (cell areas
summing to $800.1\,\text{km}^2$, matching the bounding-box area).
This resolution is representative of urban vehicular scenarios,
providing neighborhood-level spatial granularity while keeping the hop
radius $D$ required to cover a given physical distance small. Third,
trajectories are map-matched to a Beijing road graph extracted from
OpenStreetMap ($358{,}200$ nodes, $922{,}197$ edges) using a Hidden
Markov Model (HMM)~\cite{Newson2009HiddenMM}. As MPC over the full Beijing graph is infeasible at our scale,
we run benchmarks
on the subgraph formed by
keeping only the road intersections that fall inside the same
rectangle used for UTM and H3, together with the roads connecting
them; this yields $70{,}952$ nodes and $177{,}393$ edges, which is passed to MPC as public auxiliary input.
As this is the same
$800\,\text{km}^2$ rectangle used for the UTM and H3 representations,
all three representations describe the same physical region.}

\textcolor{black}{\paragraph{Benchmark parameters.}
All main cross-representation benchmarks are derived from the same
$20\,\mathrm{km}\times40\,\mathrm{km}$ Beijing study area. For each
benchmark function, the same underlying source data are represented in UTM,
H3, and Road, while the input size is fixed according to the function
definition. PTSP uses two locations (three for \texttt{IsCloser}), PTMP
uses one query location and 50 candidates, and trajectory-based PT and TT
functions use 50-sample trajectories, except \texttt{Endpoints}, which uses
only trajectory start and end locations. The AGG benchmarks use $N=100$
input records. UTM uses function-specific metric thresholds, H3 uses
resolution~8 with function-specific hop-based neighborhoods, and Road uses
bounded query-local subgraphs.}

\section{Evaluation: Multi-party Setting}
\label{eval}

We start the evaluation with the multi-party deployment model of
Figure~\ref{fig:system-model}, where the data owners act as the compute
parties.

\subsection{Representation Comparison (\texttt{RQ1})}
\label{sec:representation-comparison}

\begin{figure*}[ht!]
    \centering
    \includegraphics[width=0.85\textwidth, trim={0 7pt 0 5pt}, clip]{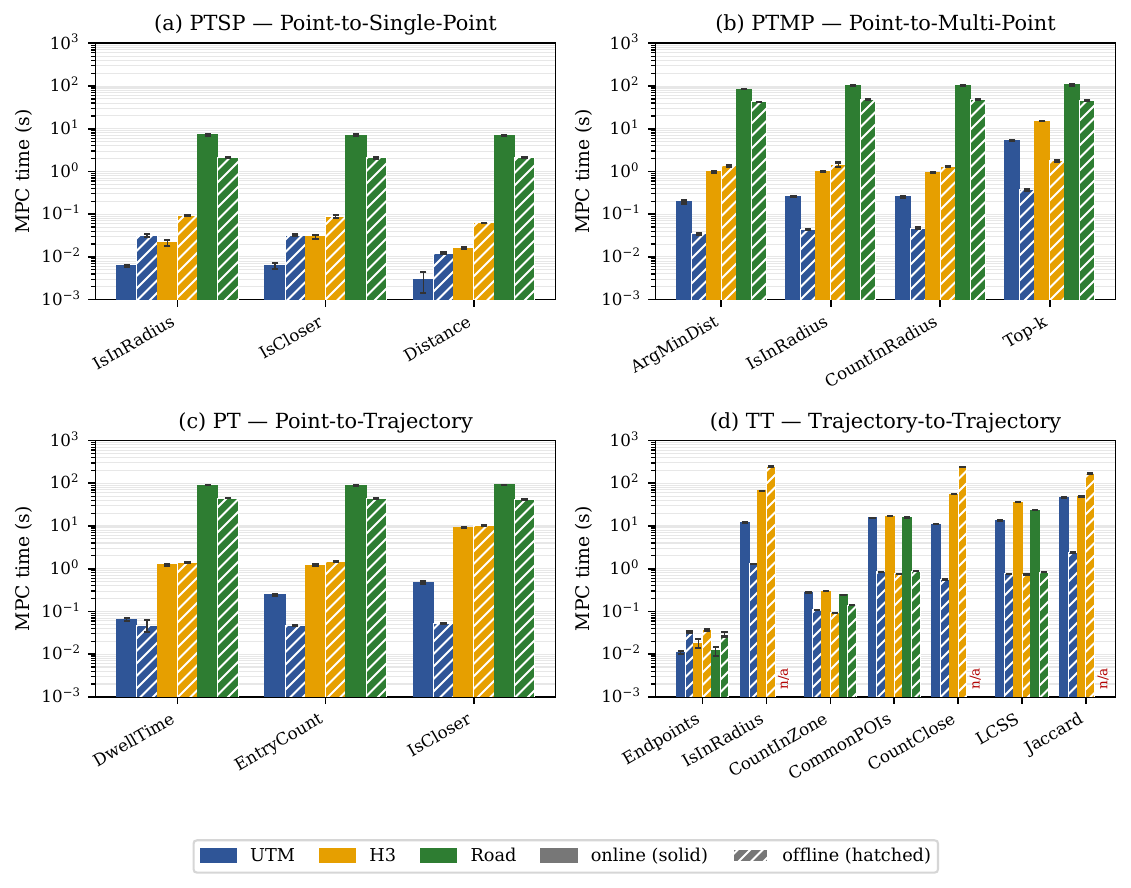}
\caption{MPC execution time across three representations (UTM, H3, Road)
for 17 location functions, grouped by class:
(a)~PTSP, (b)~PTMP, (c)~PT, and (d)~TT.
All experiments use the \semi{} protocol 
on a distributed setup with 5 runs per configuration.
    \texttt{n/a} marks configurations
    that timed out.}
    \label{fig:representation-comparison}
\end{figure*}

In this section, we evaluate how trajectory-analytics primitives perform across three spatial representations within \texttt{PriVELA} framework using the \texttt{semi2k} protocol as a baseline. Figure~\ref{fig:representation-comparison} reports execution time for PTSP, PTMP, PT, and TT  functions across all three representations. Each of 51 configurations is run five times, and mean values are reported with a 1{,}800\,s timeout.

\nm{Generally, we observe that the choice of spatial representation affects MPC cost as function complexity increases. H3 is $2$--$6\times$ more expensive than UTM for PTSP and PTMP, and up to $23\times$ more expensive for PT functions. H3 replaces UTM's single squared-distance test with a batched equality search against a precomputed disk at hop radius $D$, so query cost grows quadratically in $D$ and linearly in the input size. Communication follows the same pattern, from under $1$\,MB to about $73$\,MB for representative PTMP queries.}

\nm{The cost of protocol phases also differs between representations. For H3 in PTMP and PT, the offline phase accounts for $\approx60$\% of the total time, consistent with
the large batch of equality tests requiring preprocessing triples. 
The reported percentages are computed from the underlying absolute runtimes. For Road, the online phase accounts for $66$--$77$\% across PTSP, PTMP, and PT, reflecting the sequential interaction rounds required for graph traversal.
The bottleneck for H3 thus lies in preprocessing, whereas for Road it lies in network interaction.}

\nm{Road network tends to be the most expensive, exceeding UTM and H3 by up to 1{,}200 times.
Selected TT functions are exceptions: Endpoints, CountInZone, CommonPOIs, and LCSS demonstrate comparable performance with UTM, comparing edges or cell identifiers directly, while IsInRadius, CountClose, and Jaccard time out at $1{,}800$\,s, showing that graph representations become impractical when the algorithm needs all-pairs distance reasoning.}

\begin{takeaway}
\textbf{\textcolor{blue!70!black}{Takeaway~1:}}~Location representation affects the cost of secure computation,
as it determines how queries are executed. UTM remains efficient on its compact
coordinate pairs. H3 incurs overhead from expanding a location into a set of
grid cells, but stays competitive for equality-based queries. Road network
requires graph-based computation with multiple interaction rounds, leading to
higher costs and, in some cases, impractical runtimes. 
\end{takeaway}

\subsection{Protocol Comparison (\texttt{RQ2})}
\label{sec:protocol-comparison}

In this section, we evaluate \texttt{PriVELA} in more detail, with four protocols.
Tables~\ref{tab:bench_ptsp}--\ref{tab:bench_tt} report online and offline
execution times, as well as total communication for each
function--protocol--representation combination. \textcolor{black}{Several broad protocol-level trends are expected from the
underlying constructions. In particular, within the same majority setting,
maliciously secure protocols incur additional integrity-related overhead
relative to their semi-honest counterparts, while the replicated
honest-majority protocols avoid the OT-based preprocessing used by the
dishonest-majority protocols evaluated here. These expectations alone,
however, do not determine the observed performance ordering across our
workloads. We therefore examine how these protocol-level
costs interact with the computation pattern induced by the trajectory
representation and function. Comparisons across the two protocol families
additionally change the corruption and deployment assumptions.}

\begin{table*}[t!]
\centering
\caption{Benchmark results for \textbf{PTSP}, \textbf{PTMP}, and \textbf{PT} functions.
Columns show online/offline phase in seconds; communication in MB. A dash (---) indicates timeout.}
\label{tab:bench_point}
\label{tab:bench_pt}
\label{tab:bench_ptmp}
\label{tab:bench_ptsp}
\scriptsize
\renewcommand{\arraystretch}{1.05}
\setlength{\tabcolsep}{3.5pt}
\sisetup{round-mode=places}
\begin{tabular}{ll
  S[table-format=2.3,round-precision=3]S[table-format=3.2,round-precision=2]!{\vrule width 0.3pt}
  S[table-format=2.3,round-precision=3]S[table-format=4.2,round-precision=2]!{\vrule width 0.3pt}
  S[table-format=3.1,round-precision=1]S[table-format=3.1,round-precision=1]!{\vrule width 0.3pt}
  S[table-format=4.1,round-precision=1]
  S[table-format=5.1,round-precision=1]
  S[table-format=5.1,round-precision=1]}
\toprule
 & & \multicolumn{6}{c!{\vrule width 0.3pt}}{\textbf{Time: online\,/\,offline (s)}} & \multicolumn{3}{c}{\textbf{Communication (MB)}} \\
\cmidrule(lr){3-8} \cmidrule(lr){9-11}
{\textbf{Function}} & {\textbf{Protocol}}
  & \multicolumn{2}{c!{\vrule width 0.3pt}}{\textbf{UTM}}
  & \multicolumn{2}{c!{\vrule width 0.3pt}}{\textbf{H3}}
  & \multicolumn{2}{c!{\vrule width 0.3pt}}{\textbf{Road}}
  & {\textbf{UTM}} & {\textbf{H3}} & {\textbf{Road}} \\
\midrule
\addlinespace[0.3em]
\multicolumn{11}{l}{\textbf{PTSP}} \\
\addlinespace[0.2em] 
  Distance   & {\semi}  & 0.0029 & 0.012    & 0.016 & 0.063   & 7.03 & 2.11   & 0.0157    & 1.44   & 185 \\
             & {\rep}   & 0.0039 & 0.000023 & 0.083 & 0.0005  & 19.4 & 0.0034 & 0.000104  & 0.0515 & 1.57 \\
             & {\sy}    & 0.059  & 0.000084 & 1.18  & 0.087   & 25.0 & 0.501  & 0.0664    & 2.77   & 26.4 \\
             & {\spdz}  & 0.0043 & 0.548    & 0.221 & 22.4    & 12.9 & 676    & 20.8      & 604    & 12099 \\
  \cmidrule(l){2-11}
  IsInRadius & {\semi}  & 0.0061 & 0.031    & 0.021 & 0.091   & 7.17 & 2.10   & 0.0356    & 3.14   & 185 \\
             & {\rep}   & 0.015  & 0.0010   & 0.087 & 0.0006  & 19.4 & 0.0028 & 0.001763  & 0.0977 & 1.57 \\
             & {\sy}    & 0.067  & 0.071    & 1.23  & 0.112   & 24.8 & 0.480  & 2.60      & 2.92   & 26.5 \\
             & {\spdz}  & 0.028  & 15.3     & 0.236 & 27.0    & 12.9 & 678    & 292       & 738    & 12099 \\
  \cmidrule(l){2-11}
  IsCloser   & {\semi}  & 0.0062 & 0.032    & 0.029 & 0.088   & 7.06 & 2.10   & 0.0397    & 2.87   & 187 \\
             & {\rep}   & 0.016  & 0.0009   & 0.112 & 0.0006  & 19.2 & 0.0026 & 0.001827  & 0.0992 & 1.58 \\
             & {\sy}    & 0.069  & 0.074    & 1.25  & 0.109   & 24.9 & 0.503  & 2.60      & 2.92   & 26.5 \\
             & {\spdz}  & 0.031  & 15.5     & 0.243 & 25.0    & 12.8 & 688    & 292       & 675    & 12168 \\
\midrule
\addlinespace[0.3em]
\multicolumn{11}{l}{\textbf{PTMP}} \\
\addlinespace[0.2em]
  ArgMin    & {\semi}  & 0.194 & 0.035   & 0.979 & 1.36  & 84.2 & 42.5 & 0.5902 & 73.6  & 4183 \\
  Dist              & {\rep}   & 0.572 & 0.0009  & 2.84  & 0.012 & 257  & 0.022 & 0.0132 & 2.60  & 25.5 \\
                & {\sy}    & 0.820 & 0.077   & 4.84  & 1.73  & 311  & 8.83  & 3.20   & 32.9  & 358 \\
                & {\spdz}  & 0.395 & 16.7    & 2.32  & 283   & \multicolumn{2}{c!{\vrule width 0.3pt}}{---} & 315 & 8841 & {---} \\
  \cmidrule(l){2-11}
  IsIn   & {\semi}  & 0.261 & 0.043   & 0.986 & 1.44  & 103  & 47.7 & 0.8478 & 73.4  & 4393 \\
  Radius              & {\rep}   & 0.722 & 0.0006  & 2.93  & 0.010 & 318  & 0.026 & 0.0214 & 2.60  & 33.9 \\
                & {\sy}    & 1.02  & 0.088   & 4.84  & 1.68  & 366  & 11.7  & 3.32   & 32.9  & 434 \\
                & {\spdz}  & 0.507 & 17.5    & 2.37  & 293   & \multicolumn{2}{c!{\vrule width 0.3pt}}{---} & 336 & 8837 & {---} \\
  \cmidrule(l){2-11}
  CountIn & {\semi}  & 0.254 & 0.047   & 0.943 & 1.28  & 104  & 48.7 & 0.6470 & 73.3  & 4393 \\
  Radius              & {\rep}   & 0.696 & 0.0008  & 2.84  & 0.011 & 322  & 0.028 & 0.0190 & 2.61  & 33.9 \\
                & {\sy}    & 0.979 & 0.096   & 4.80  & 1.70  & 366  & 11.7  & 3.31   & 32.9  & 433 \\
                & {\spdz}  & 0.516 & 17.6    & 2.35  & 294   & \multicolumn{2}{c!{\vrule width 0.3pt}}{---} & 333 & 8853 & {---} \\
  \cmidrule(l){2-11}
  Top-$k$       & {\semi}  & 5.31  & 0.369   & 14.9  & 1.77  & 107  & 46.3 & 21.3   & 94.6  & 4204 \\
                & {\rep}   & 16.6  & 0.0020  & 45.7  & 0.012 & 323  & 0.027 & 0.5515 & 3.22  & 26.2 \\
                & {\sy}    & 18.9  & 0.274   & 51.8  & 1.89  & 376  & 9.42  & 19.8   & 64.6  & 390 \\
                & {\spdz}  & 10.1  & 108     & 17.1  & 408   & \multicolumn{2}{c!{\vrule width 0.3pt}}{---} & 3850 & 14506 & {---} \\
\midrule
\addlinespace[0.3em]
\multicolumn{11}{l}{\textbf{PT}} \\
\addlinespace[0.2em]
  DwellTime  & {\semi}  & 0.065 & 0.047   & 1.24 & 1.40   & 90.5 & 44.4 & 0.3571   & 74.2  & 4022 \\
             & {\rep}   & 0.187 & 0.0004  & 3.58 & 0.0099 & 277  & 0.024 & 0.008067 & 2.63  & 31.1 \\
             & {\sy}    & 0.295 & 0.073   & 5.72 & 1.68   & 319  & 11.8  & 2.75     & 33.6  & 405 \\
             & {\spdz}  & 0.131 & 16.0    & 2.84 & 285    & \multicolumn{2}{c!{\vrule width 0.3pt}}{---} & 306 & 8881 & {---} \\
  \cmidrule(l){2-11}
  Entry & {\semi}  & 0.244 & 0.047   & 1.21 & 1.46   & 89.4 & 44.0 & 1.21     & 73.7  & 4022 \\
  Count           & {\rep}   & 0.729 & 0.0006  & 3.41 & 0.0093 & 274  & 0.026 & 0.0308   & 2.62  & 31.1 \\
             & {\sy}    & 0.922 & 0.081   & 5.49 & 1.70   & 319  & 11.7  & 3.29     & 33.6  & 405 \\
             & {\spdz}  & 0.477 & 18.1    & 2.79 & 284    & \multicolumn{2}{c!{\vrule width 0.3pt}}{---} & 359 & 8874 & {---} \\
  \cmidrule(l){2-11}
  IsCloser   & {\semi}  & 0.485 & 0.053   & 9.30 & 10.3   & 91.3 & 41.6 & 1.48     & 571   & 3863 \\
             & {\rep}   & 1.35  & 0.0011  & 25.7 & 0.029  & 277  & 0.025 & 0.0388   & 19.6  & 25.8 \\
             & {\sy}    & 1.68  & 0.092   & 36.0 & 10.9   & 334  & 8.98  & 3.86     & 241   & 360 \\
             & {\spdz}  & 0.822 & 18.9    & 19.8 & 1986   & \multicolumn{2}{c!{\vrule width 0.3pt}}{---} & 380 & 65243 & {---} \\
\bottomrule
\end{tabular}%
\end{table*}

\nm{Semi-honest protocols differ mainly in preprocessing. \rep{} achieves near-zero offline times across PTSP, PTMP, and PT for all representations (Table~\ref{tab:bench_ptsp}), optimizing multiplications via a single-round resharing step~\cite{araki2016high}. \semi{}, by contrast, requires OT-based Beaver triple generation, with offline costs growing with circuit size, from milliseconds for PTSP on UTM to tens of seconds for PTMP and PT on Road Network. Both protocols incur higher offline time in the TT class (Table~\ref{tab:bench_tt}), especially \semi{} on pairwise-distance H3 primitives.}

\begin{table*}[t]
\centering
\caption{Benchmark results for \textbf{TT} functions. Time columns show online\,/\,offline phase in seconds; communication in MB. A dash (---) indicates timeout.}
\label{tab:bench_tt}
\scriptsize
\renewcommand{\arraystretch}{1.05}
\setlength{\tabcolsep}{3.5pt}
\sisetup{round-mode=places, round-precision=2}
\begin{tabular}{ll
  S[table-format=3.2]S[table-format=3.2]!{\vrule width 0.3pt}
  S[table-format=3.2]S[table-format=3.2]!{\vrule width 0.3pt}
  S[table-format=3.2]S[table-format=3.2]!{\vrule width 0.3pt}
  S[table-format=4.1,round-precision=1]
  S[table-format=5.1,round-precision=1]
  S[table-format=4.1,round-precision=1]}
\toprule
 & & \multicolumn{6}{c!{\vrule width 0.3pt}}{\textbf{Time: online\,/\,offline (s)}} & \multicolumn{3}{c}{\textbf{Communication (MB)}} \\
\cmidrule(lr){3-8} \cmidrule(lr){9-11}
{\textbf{Function}} & {\textbf{Protocol}} & \multicolumn{2}{c!{\vrule width 0.3pt}}{\textbf{UTM}} & \multicolumn{2}{c!{\vrule width 0.3pt}}{\textbf{H3}} & \multicolumn{2}{c!{\vrule width 0.3pt}}{\textbf{Road}} & {\textbf{UTM}} & {\textbf{H3}} & {\textbf{Road}} \\
\midrule
  Endpoints & {\semi} & 0.011 & 0.033 & 0.018 & 0.037 & 0.012 & 0.029 & 0.0516 & 0.0389 & 0.0389 \\
   & {\rep} & 0.034 & 0.0005 & 0.032 & 0.0006 & 0.033 & 0.0005 & 0.002254 & 0.001946 & 0.001946 \\
   & {\sy} & 0.086 & 0.074 & 0.085 & 0.074 & 0.084 & 0.071 & 2.61 & 2.60 & 2.60 \\
   &  {\spdz} & 0.032 & 15.5 & 0.031 & 15.3 & 0.018 & 13.9 & 289 & 289 & 289 \\
  \cmidrule(l){2-11}
  IsIn & {\semi} & 12.1 & 1.29 & 66.8 & 245 & \multicolumn{2}{c!{\vrule width 0.3pt}}{---} & 132 & 14121 & {---} \\
   Radius & {\rep} & 36.5 & 0.063 & 166 & 0.479 & \multicolumn{2}{c!{\vrule width 0.3pt}}{---} & 1.98 & 395 & {---} \\
   & {\sy} & \multicolumn{2}{c!{\vrule width 0.3pt}}{---} & 362 & 168 & \multicolumn{2}{c!{\vrule width 0.3pt}}{---} & {---} & 4220 & {---} \\
   & {\spdz} & \multicolumn{2}{c!{\vrule width 0.3pt}}{---} & \multicolumn{2}{c!{\vrule width 0.3pt}}{---} & \multicolumn{2}{c!{\vrule width 0.3pt}}{---} & {---} & {---} & {---} \\
  \cmidrule(l){2-11}
  CountIn & {\semi} & 0.278 & 0.108 & 0.297 & 0.092 & 0.244 & 0.139 & 4.07 & 2.57 & 1.58 \\
   Zone & {\rep} & 0.211 & 0.001 & 0.208 & 0.001 & 0.203 & 0.051 & 0.10 & 0.09 & 0.09 \\
   & {\sy} & 0.348 & 0.069 & 0.360 & 0.066 & 1.238 & 0.191 & 3.50 & 3.45 & 7.24 \\
   & {\spdz} & 0.538 & 25.26 & 0.542 & 24.93 & 0.536 & 24.93 & 551 & 677 & 677 \\
  \cmidrule(l){2-11}
  Common & {\semi} & 15.75 & 0.843 & 17.06 & 0.766 & 15.80 & 0.867 & 52.3 & 37.9 & 30.7 \\
   POIs & {\rep} & 12.13 & 0.004 & 11.78 & 0.003 & 11.67 & 0.057 & 1.35 & 1.26 & 1.33 \\
   & {\sy} & 14.73 & 0.412 & 14.14 & 0.432 & 87.73 & 0.646 & 58.4 & 60.5 & 169 \\
   & {\spdz} & 30.36 & 190.0 & 28.68 & 188.1 & 29.76 & 190.0 & 5915 & 7321 & 7321 \\
  \cmidrule(l){2-11}
  Count & {\semi} & 11.0 & 0.557 & 55.6 & 244 & \multicolumn{2}{c!{\vrule width 0.3pt}}{---} & 47.5 & 14067 & {---} \\
   Close & {\rep} & 30.9 & 0.038 & 133 & 0.469 & \multicolumn{2}{c!{\vrule width 0.3pt}}{---} & 0.9137 & 394 & {---} \\
   & {\sy} & \multicolumn{2}{c!{\vrule width 0.3pt}}{---} & 319 & 167 & \multicolumn{2}{c!{\vrule width 0.3pt}}{---} & {---} & 4185 & {---} \\
   & {\spdz} & \multicolumn{2}{c!{\vrule width 0.3pt}}{---} & \multicolumn{2}{c!{\vrule width 0.3pt}}{---} & \multicolumn{2}{c!{\vrule width 0.3pt}}{---} & {---} & {---} & {---} \\
  \cmidrule(l){2-11}
  LCSS & {\semi} & 13.47 & 0.760 & 35.89 & 0.731 & 23.29 & 0.823 & 54.0 & 46.9 & 42.0 \\
   & {\rep} & 9.918 & 0.003 & 26.61 & 0.003 & 17.54 & 0.057 & 1.09 & 1.18 & 1.17 \\
   & {\sy} & 11.89 & 0.323 & 27.42 & 0.324 & 111.7 & 0.522 & 38.2 & 78.3 & 199 \\
   & {\spdz} & 22.33 & 174.5 & 40.07 & 193.4 & 39.18 & 191.1 & 4972 & 6776 & 6776 \\
  \cmidrule(l){2-11}
  Jaccard & {\semi} & 46.7 & 2.38 & 49.3 & 169 & \multicolumn{2}{c!{\vrule width 0.3pt}}{---} & 196 & 9626 & {---} \\
   & {\rep} & 135 & 0.498 & 129 & 0.333 & \multicolumn{2}{c!{\vrule width 0.3pt}}{---} & 3.75 & 279 & {---} \\
   & {\sy} & 162 & 3.13 & 202 & 121 & \multicolumn{2}{c!{\vrule width 0.3pt}}{---} & 275 & 3061 & {---} \\
   & {\spdz} & \multicolumn{2}{c!{\vrule width 0.3pt}}{---} & \multicolumn{2}{c!{\vrule width 0.3pt}}{---} & \multicolumn{2}{c!{\vrule width 0.3pt}}{---} & {---} & {---} & {---} \\
\bottomrule
\end{tabular}%
\end{table*}

\textcolor{black}{\rep{} achieves the lowest communication in many evaluated configurations,
typically $1$--$2$ orders of magnitude below \semi{} (e.g., 33.9\,MB vs.\ 4{,}393\,MB for PTMP CountInRadius on Road). However, these protocols rely
on different corruption assumptions: \rep{} is a three-party
honest-majority protocol, whereas \semi{} operates in the
dishonest-majority setting. Their performance therefore reflects different
deployment assumptions and should not be interpreted as a comparison under
equivalent security models. Empirically, across PTSP, PTMP, and PT, \rep{} is consistently slower online
than \semi{}, while requiring substantially less communication. For the
equality-dominated TT primitives CountInZone, CommonPOIs, and LCSS, \rep{} is
approximately $25\%$ faster online than \semi{} across representations,
whereas it remains approximately $3\times$ slower for the distance-heavy
IsInRadius and CountClose queries. Thus, the observed trade-off is
deployment-dependent: \rep{} favors low communication under a three-party
honest-majority assumption, while \semi{} provides faster online execution
under a dishonest-majority assumption.}

On heavy computations, \sy{} shows lower communication than \semi{},
with ${\sim}7\times$ lower communication on Road PTSP,
${\sim}10\times$ lower on Road PTMP and PT
(e.g., 433\,MB vs.\ 4{,}393\,MB for CountInRadius), and
${\sim}2\times$ lower on H3 PTMP/PT. On lightweight UTM circuits,
this trend reverses, with \sy{} requiring more communication than \semi{}
for PTSP, PT, and most PTMP functions. In contrast, \spdz{} has a
qualitatively different cost profile: its MAC-authenticated OT-based offline
phase dominates nearly every configuration. For PTSP IsInRadius on UTM,
the offline phase alone requires $15.3$\,s, while heavier H3 functions reach
hundreds of seconds; communication likewise exceeds the other protocols by
orders of magnitude.

\begin{takeaway}

\textbf{\textcolor{blue!70!black}{Takeaway~2:}}~\textcolor{black}{Some efficiency trends can be expected beforehand from the characteristics of the evaluated MPC protocols.
In our evaluated
families},\textcolor{black}{honest-majority protocols avoid the OT-based preprocessing used by
the dishonest-majority protocols, while semi-honest variants omit the
additional checks required for malicious security. Our measurements confirm
these general trends, but show that their practical impact also depends on the
function and its computation pattern. In particular, \rep{} requires
substantially less communication than \semi{} but is slower online across
PTSP, PTMP, and PT, while it is faster for some equality-dominated TT
functions. Moreover, \sy{} can require less communication than \semi{} for
some Road-network functions. Since these latter comparisons cross majority
settings, they reflect different protocol and deployment assumptions and
should not be interpreted as a direct comparison of malicious versus
semi-honest security.}

\end{takeaway}

\textcolor{black}{The performance difference between semi-honest and
malicious protocols is not uniform across our workloads. Within the
dishonest-majority setting, \spdz{} is dominated by authenticated
preprocessing; for example, on H3 PTMP \texttt{ArgMinDist}, the offline
time increases from 1.36\,s under \semi{} to 283\,s under \spdz{}, while
communication increases from 73.6\,MB to 8{,}841\,MB. The honest-majority
pair shows a different profile: across the completed Road PTMP and PT
functions, \sy{} is approximately $14$--$21\%$ slower online than \rep{},
while requiring approximately $13$--$15\times$ more communication. Thus, our evaluation shows that the relative cost of semi-honest and malicious
protocols can vary across UTM, H3, and Road. The differences
appear across online time, preprocessing time, and communication, indicating
that the security--efficiency trade-off depends on the representation-specific
computation of each function.}

\begin{takeaway}
\textbf{\textcolor{blue!70!black}{Takeaway~3:}}~Protocol overhead, function complexity, and representation cost \textit{in combination} define a feasibility boundary. \textcolor{black}{The high overhead of \spdz{} is
expected from the characteristics of the protocol; our measurements quantify
how this overhead interacts with the spatial representation. For example,
under \spdz{}, PTMP \textsc{IsInRadius} completes for UTM and H3 but exceeds
our benchmark limit for Road. The same pattern occurs for the other evaluated
PTMP functions. Thus, representation choice can substantially affect whether
a function completes within the benchmark limits, even when the MPC protocol
and high-level function are fixed.}
\end{takeaway}

\subsubsection{Binary protocols}
\label{sec:binary-protocols}

\nm{Results indicate that a subset of evaluated functions (e.g.,  CommonPOIs, LCSS, and CountInZone) relies heavily on equality or membership checks rather than distance arithmetic. Discrete spatial representations such as H3 naturally align with this structure. However, this advantage is not observed under arithmetic-circuit protocols, where equality operations require costly bit decomposition. To assess this potential, we additionally implement these representative functions as Boolean circuits using \semibin{} protocol~\cite{mpspdz}.}

\begin{figure}[t]
    \centering
    \includegraphics[width=0.8\linewidth]{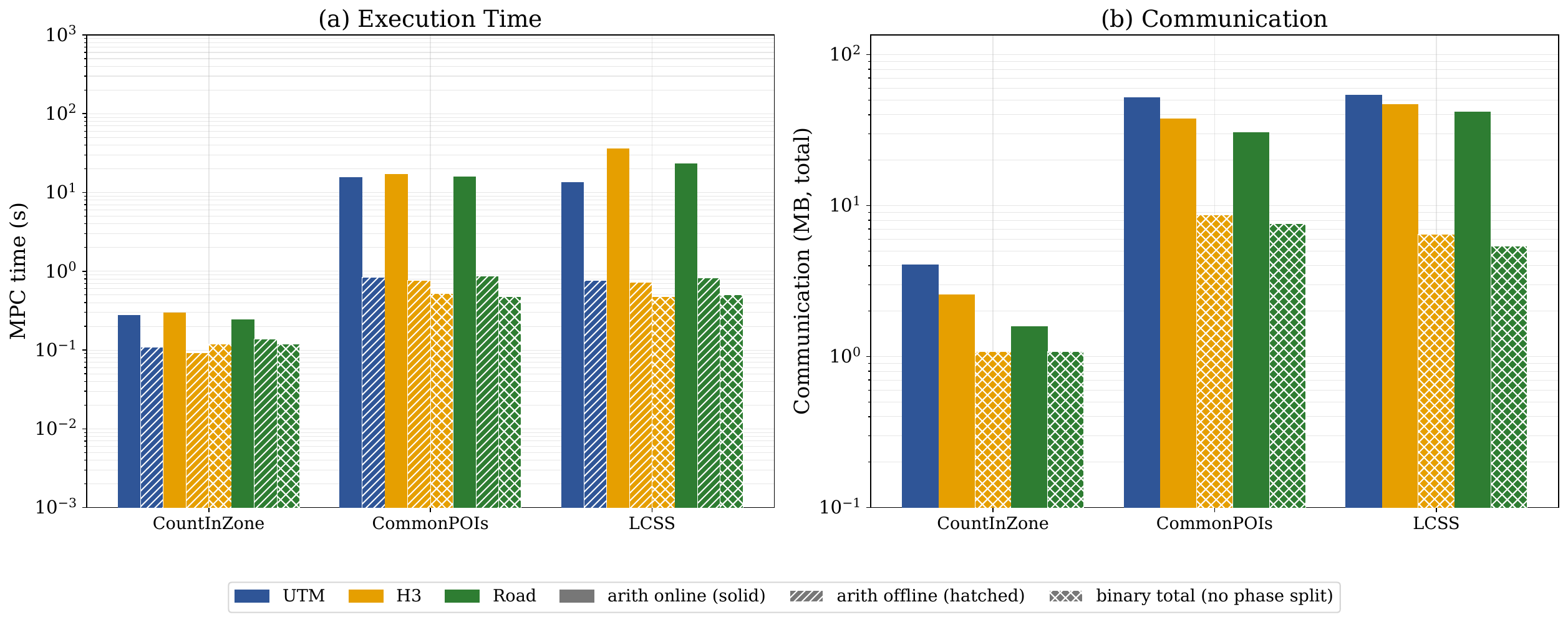}
    \caption{\textcolor{black}{Comparative performance of binary (Semi-Bin) protocols on selected functions.
    For Semi-Bin, MP-SPDZ reports only combined time.}}
    \label{fig:binary-vs-arith}
\end{figure}

\nm{Figure~\ref{fig:binary-vs-arith} compares the arithmetic
and binary implementations within the same representation. \semibin{} outperforms \semi{} on H3 and Road representations with up to ${\approx}76\times$ speedups, with  $2$--$7\times$ less communication. \textcolor{black}{For UTM, exact coordinate equality would require two
independently sampled positions to have identical projected coordinates,
which is generally too strict for spatial matching. We therefore define a
UTM match using a public metric tolerance,
$d^2(p_1,p_2)\leq R^2$, the binary circuit expands into large AND-gate networks, and \semibin{} exceeds available memory on representations. In contrast, H3 and Road already map continuous
positions to discrete spatial units. We conclude that protocol and representation must thus be chosen jointly: binary circuits accelerate discrete-representation equality checks but penalize arithmetic operations.}
Note that MP-SPDZ does not provide a breakdown of the offline/online split for \semibin{}, so we report only a combined time.
}

\textcolor{black}{A complete binary evaluation across all functions and representations was not
feasible in integer-dominant functions, where a secret integer operation expands into a circuit
whose gate count grows with operand bit width.
This complexity exceeds the compile budget of ten million instructions under binary circuits for some functions.
Furthermore, the binary protocol lacks the secure-shuffle
and oblivious-lookup primitives that Dijkstra relies on in road-network queries.
Binary and arithmetic protocols are thus complementary: binary circuits
accelerate equality-dominated queries on discrete representations, while
arithmetic protocols remain practical for continuous coordinates or 
distance-based graph queries.}

\subsection{Scalability (\texttt{RQ3})}

\begin{figure*}[t!]
  \centering
  \includegraphics[width=\textwidth, trim={0 0 0 20cm}, clip]{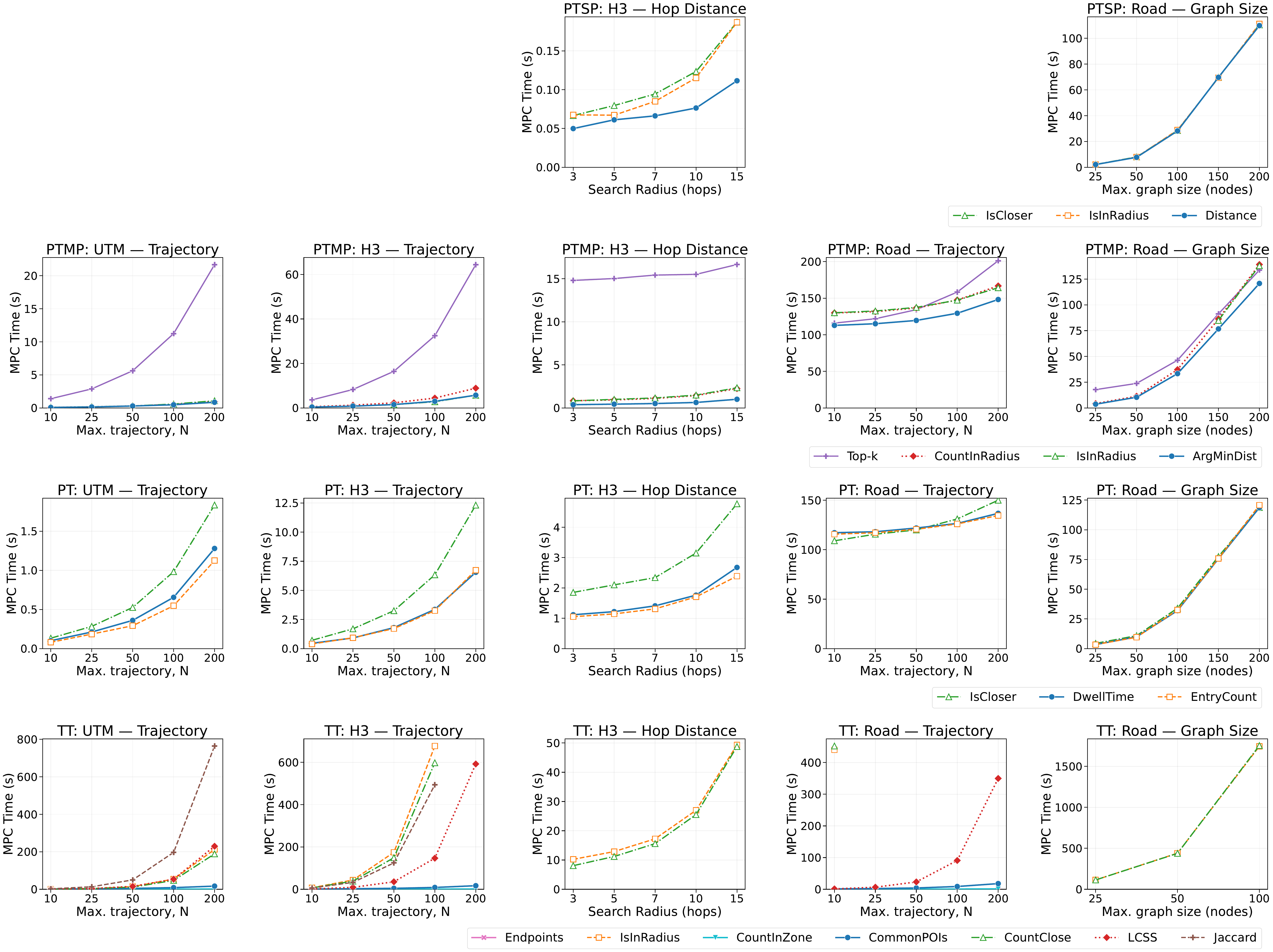}
  \caption{Scalability of PTMP, PT, and TT functions, evaluated with \texttt{semi2k}. Rows correspond to query classes; columns vary by representation: UTM scales input size, H3 scales input size and hop radius, and Road scales input size and graph size. 
  Reported times are averaged over five runs.
  }
  \label{fig:scalability-combined}
\end{figure*}

We evaluate scalability by increasing input size and parameters (trajectory length, search radius, or graph size) and measuring MPC time. Figure~\ref{fig:scalability-combined} presents results as a $3 \times 5$ facet grid, where rows correspond to query classes (\texttt{PTMP}, \texttt{PT}, \texttt{TT}) and columns to representation-specific scaling parameters. The \texttt{PTSP} class is omitted as it mostly exhibits constant-time behavior for point-to-point operations. Each point reports the mean over $5$ runs; executions exceeding 1,800 s are treated as timeouts. For UTM, the only scaling parameter is input size (trajectory length $n$ or candidate set size $N$). For H3, we vary input size and the public hop radius $D$, and for road networks, input size and graph size $V$.

 \texttt{PT} and \texttt{PTMP} functions under UTM and H3 scale linearly with input size. This behavior is consistent for functions such as IsInRadius, CountInRadius, and ArgMinDist, where each additional element introduces a fixed number of secure comparisons or aggregations. In contrast, \texttt{TT} functions show steeper growth, as they require pairwise comparisons between trajectory elements. This is visible in functions such as CountClose and Jaccard, where execution time increases rapidly with trajectory length due to the quadratic number of interactions.

Representation-specific parameters introduce an independent scaling dimension that dominates cost at larger values. For H3, increasing the hop radius $D$ expands the neighborhood size quadratically, directly increasing the number of equality or membership checks. This causes a consistent upward shift across all H3 plots as $D$ increases, even when input size is fixed. For road networks, increasing graph size leads to a sharp runtime increase across all query classes, as operations are performed over a dense adjacency structure growing quadratically with the number of nodes. As a result, several TT and PTMP functions reach timeouts at larger graph sizes.

\begin{takeaway}
\textbf{\textcolor{blue!70!black}{Takeaway~4:}}~The results show that scalability in MPC-based location analytics is determined by the dominant computational pattern induced by the representation: linear scans for UTM, equality-focused comparisons for H3, and graph-based traversals within road networks.
\end{takeaway}

\section{Evaluation: Outsourced Setting}
\label{ssec:outsource}

\begin{table*}[t!]\centering\scriptsize
\caption{Benchmark results for the \textbf{AGG} group at $N=100$. Time columns show online\,/\,offline phase (s); communication in MB. \textsc{AggStats} and \textsc{AggHeatmap} are representation-independent. A dash (---) marks a timeout ($>$1800\,s).}
    \label{tab:bench_agg}
\setlength{\tabcolsep}{3pt}
\begin{tabular}{ll rr | rr | rr | rrr}
\toprule
\textbf{Function} & \textbf{Protocol} & \multicolumn{6}{c|}{Time: online\,/\,offline (s)} & \multicolumn{3}{c}{Communication (MB)} \\
\midrule
AggStats & {\semi} & \multicolumn{6}{c|}{6.00 / 0.109} & \multicolumn{3}{c}{2.0} \\
 & {\rep} & \multicolumn{6}{c|}{2.60 / 0.000} & \multicolumn{3}{c}{0.054} \\
 & {\sy} & \multicolumn{6}{c|}{3.39 / 0.082} & \multicolumn{3}{c}{5.1} \\
 & {\spdz} & \multicolumn{6}{c|}{10.12 / 29.65} & \multicolumn{3}{c}{419} \\
\midrule
AggHeatmap & {\semi} & \multicolumn{6}{c|}{8.29 / 0.331} & \multicolumn{3}{c}{9.9} \\
 & {\rep} & \multicolumn{6}{c|}{3.66 / 0.003} & \multicolumn{3}{c}{0.278} \\
 & {\sy} & \multicolumn{6}{c|}{4.43 / 0.151} & \multicolumn{3}{c}{5.7} \\
 & {\spdz} & \multicolumn{6}{c|}{8.82 / 126.3} & \multicolumn{3}{c}{3050} \\
\midrule
& & \multicolumn{2}{c|}{\textbf{UTM}} & \multicolumn{2}{c|}{\textbf{H3}} & \multicolumn{2}{c|}{\textbf{Road}} & \textbf{UTM} & \textbf{H3} & \textbf{Road} \\
\midrule
AggCount & {\semi} & 0.002 & 0.024 & 131.7 & 4.86 & 18.86 & 25.84 & 0.743 & 425 & 3843 \\
 InRadius & {\rep} & 0.010 & 0.000 & 148.7 & 0.008 & 17.80 & 0.009 & 0.019 & 14.6 & 22.7 \\
 & {\sy} & 0.057 & 0.024 & 162.7 & 3.36 & 27.15 & 5.90 & 2.7 & 1089 & 284 \\
 & {\spdz} & 0.028 & 14.85 & 118.4 & 1036.4 & \multicolumn{2}{c|}{---} & 334 & 33675 & --- \\
\midrule
AggCountClose & {\semi} & 0.008 & 0.272 & \multicolumn{2}{c|}{---} & \multicolumn{2}{c|}{---} & 36.0 & --- & --- \\
 & {\rep} & 0.017 & 0.002 & \multicolumn{2}{c|}{---} & \multicolumn{2}{c|}{---} & 0.810 & --- & --- \\
 & {\sy} & 0.291 & 0.326 & \multicolumn{2}{c|}{---} & \multicolumn{2}{c|}{---} & 7.7 & --- & --- \\
 & {\spdz} & 0.481 & 124.1 & \multicolumn{2}{c|}{---} & \multicolumn{2}{c|}{---} & 4637 & --- & --- \\
\bottomrule
\end{tabular}
\end{table*}

In this section, we evaluate the fifth function group, Aggregate over Trajectories
(\texttt{AGG}), in the \emph{outsourced} setting (Figure~\ref{fig:system-model}).
In this setting, data owners (clients) secret-share their trajectory inputs to
computing servers, which aggregate and evaluate the target function.

Table~\ref{tab:bench_agg} summarizes the computation time and communication of the
four functions for $N{=}100$ clients, across the three representations and four protocols, following the structure of the evaluation in the previous Section~\ref{eval}.
AggStats and AggHeatmap are
representation-agnostic, as each client computes a scalar feature or a single cell label over the trajectory \emph{locally} before secret-sharing. We therefore report a single figure for them. In contrast, AggCountInRadius
and AggCountClose compute representation-dependent proximity $d(\ell_i,\ell_j)\le R$
inside their circuits, and its evaluation differs across representations.

Across the settings, the representation-agnostic AggStats
and AggHeatmap functions complete in under ten seconds online under all semi-honest protocols,  with practical   
communication under \rep{}. The more complex operations within AggCountInRadius increase computation time to $130$--$163$\,s under H3 and $18$--$27$\,s
under Road Network. AggCountClose remains feasible only under UTM.
Across protocols, we observe similar trends as for the two-party functions (Section~\ref{eval}): \rep{} minimizes communication and computation, \semi{} also demonstrates practical online performance, and \sy{} adds a modest overhead for
malicious security. The 
 large offline overhead in \spdz{} remains the limiting factor.

\begin{figure*}[t]
  \centering
  \includegraphics[width=0.9\linewidth]{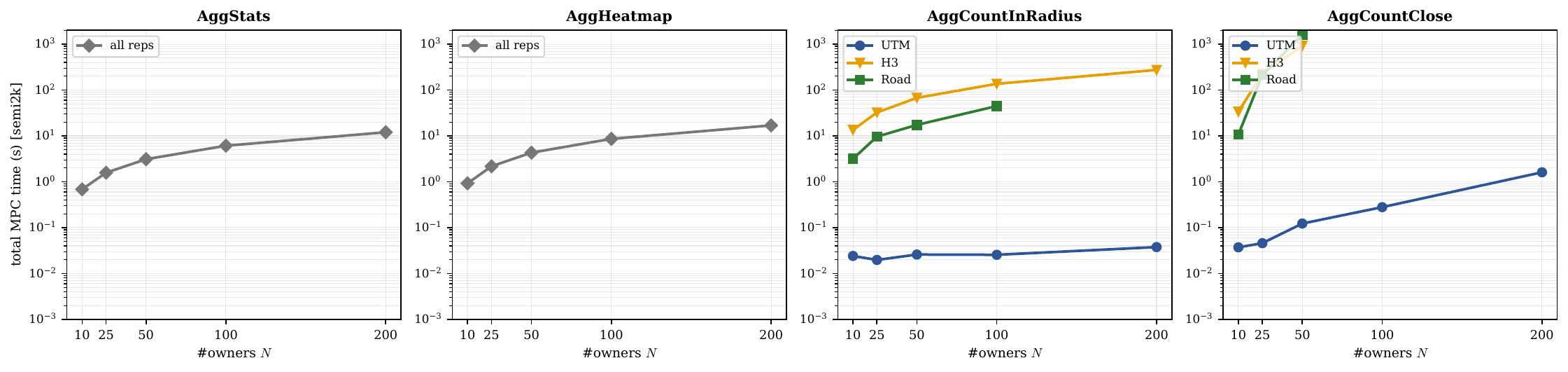}
  \caption{Scalability of the \texttt{AGG} group with the number of owners $N$
    (\textsc{semi2k} protocol).}
  \label{fig:agg_scalability}
\end{figure*}

Finally, Figure~\ref{fig:agg_scalability} demonstrates the total MPC time for the functions as the number of owners grows from $10$ to $200$, for \semi{} protocol. The lightweight AggStats and AggHeatmap functions scale well, with the total time within $20$\,s 
at $N{=}200$. The representation-dependent functions scale according to their aggregation structure:
AggCountInRadius scales linearly, while 
AggCountClose computes all pairwise comparisons and scales quadratically,  exceeding the timeouts beyond $N{=}50$ for H3 and Road implementations.
Overall, these results indicate that scalability limits are set by the representation-specific cost of the in-circuit location operations.

\begin{takeaway}
\textbf{\textcolor{blue!70!black}{Takeaway~5:}}~In the outsourced setting, scaling
over the number of clients $N$ becomes most important, and therefore requires more
lightweight protocols and MPC primitives. Aggregation remains efficient when the
representation complexity can be reduced locally, and becomes representation-bound
 when core primitives must be evaluated within the circuits.

\end{takeaway}

\section{Representation and Protocol Selection Guidelines}
\label{guideline}

\begin{figure*}[tbp]
  \centering
  \resizebox{\textwidth}{!}{%
  \begin{tikzpicture}[
    rec/.style={rectangle, draw=fcgray!35, line width=0.4pt, align=left,
      font=\scriptsize\sffamily, text=fcgray, inner sep=4pt, text width=4.4cm, fill=bRec},
    colhd/.style={align=center, font=\scriptsize\sffamily, text=fcgray},
    note/.style={align=center, font=\footnotesize\sffamily, text=fcgray},
    leg/.style={rectangle, draw=fcgray!35, minimum width=0.45cm, minimum height=0.3cm},
  ]
  \def\xa{0}
  \pgfmathsetmacro{\xb}{\xa+3*\sq+\cellgap}
  \pgfmathsetmacro{\xc}{\xb+4*\sq+\cellgap}
  \pgfmathsetmacro{\xd}{\xc+3*\sq+\cellgap}
  \pgfmathsetmacro{\xe}{\xd+7*\sq+\cellgap}
  \pgfmathsetmacro{\xend}{\xe+4*\sq}
  \pgfmathsetmacro{\xrec}{\xend+\cellgap+2.3}
  \pgfmathsetmacro{\ma}{\xa+1.5*\sq}\pgfmathsetmacro{\mb}{\xb+2*\sq}
  \pgfmathsetmacro{\mc}{\xc+1.5*\sq}\pgfmathsetmacro{\md}{\xd+3.5*\sq}\pgfmathsetmacro{\me}{\xe+2*\sq}
  \def\ru{0}
  \pgfmathsetmacro{\rh}{\ru-4*\sq-0.65}
  \pgfmathsetmacro{\rr}{\rh-4*\sq-0.65}
  \pgfmathsetmacro{\titlex}{(\xa+\xend)/2}
  \node[colhd] at (\ma,1.55){PTSP};\node[colhd] at (\mb,1.55){PTMP};
  \node[colhd] at (\mc,1.55){PT};\node[colhd] at (\md,1.55){TT};\node[colhd] at (\me,1.55){AGG};
  \node[colhd] at (\xrec,1.55){Selection guidance};
  \gridnames{\xa}{0.12}{Distance,IsInRadius,IsCloser}
  \gridnames{\xb}{0.12}{ArgMinDist,IsInRadius,CountInRadius,Top-$k$}
  \gridnames{\xc}{0.12}{DwellTime,EntryCount,IsCloser}
  \gridnames{\xd}{0.12}{Endpoints,IsInRadius,CountInZone,CommonPOIs,CountClose,LCSS,Jaccard}
  \gridnames{\xe}{0.12}{AggStats,AggHeatmap,AggCountInRadius,AggCountClose}
  \foreach \blocktop in {\ru,\rh,\rr}{%
    \foreach \p/\k in {Sem/0,Rep/1,SY/2,Spd/3}{%
      \node[font=\tiny\sffamily,text=fcgray,anchor=east]
        at ({\xa-0.12},{\blocktop-\k*\sq-0.5*\sq}) {\p};}}
  \pgfmathsetmacro{\repx}{\xa-0.72}
  \node[align=left,font=\scriptsize\sffamily,text=fcgray,text width=2.1cm,anchor=east]
    at (\repx,{\ru-2*\sq}){UTM};
  \node[align=left,font=\scriptsize\sffamily,text=fcgray,text width=2.1cm,anchor=east]
    at (\repx,{\rh-2*\sq}){H3};
  \node[align=left,font=\scriptsize\sffamily,text=fcgray,text width=2.1cm,anchor=east]
    at (\repx,{\rr-2*\sq}){Road};
  \gridcell{\xa}{\ru}{3}{bCheap,bCheap,bCheap}{bCheap,bCheap,bCheap}{bCheap,bCheap,bCheap}{bCheap,bExp,bExp}
  \gridcell{\xb}{\ru}{4}{bCheap,bCheap,bCheap,bMod}{bCheap,bCheap,bCheap,bExp}{bCheap,bMod,bMod,bExp}{bExp,bExp,bExp,bVexp}
  \gridcell{\xc}{\ru}{3}{bCheap,bCheap,bCheap}{bCheap,bCheap,bMod}{bCheap,bMod,bMod}{bExp,bExp,bExp}
  \gridcell{\xd}{\ru}{7}{bCheap,bExp,bCheap,bExp,bExp,bExp,bExp}{bCheap,bExp,bCheap,bExp,bExp,bMod,bVexp}{bCheap,bInf,bCheap,bExp,bInf,bExp,bVexp}{bExp,bInf,bExp,bVexp,bInf,bVexp,bInf}
  \gridcell{\xe}{\ru}{4}{bMod,bMod,bCheap,bCheap}{bMod,bMod,bCheap,bCheap}{bMod,bMod,bCheap,bCheap}{bExp,bVexp,bExp,bVexp}
  \node[rec] at (\xrec,{\ru-2*\sq+0.31}){Straight-line distance \& proximity; cheapest overall. Spdz2k's large offline phase raises even PTSP to expensive.};
  \gridcell{\xa}{\rh}{3}{bCheap,bCheap,bCheap}{bCheap,bCheap,bCheap}{bMod,bMod,bMod}{bExp,bExp,bExp}
  \gridcell{\xb}{\rh}{4}{bMod,bMod,bMod,bExp}{bMod,bMod,bMod,bExp}{bMod,bMod,bMod,bExp}{bVexp,bVexp,bVexp,bVexp}
  \gridcell{\xc}{\rh}{3}{bMod,bMod,bExp}{bMod,bMod,bExp}{bMod,bMod,bExp}{bVexp,bVexp,bInf}
  \gridcell{\xd}{\rh}{7}{bCheap,bVexp,bCheap,bExp,bVexp,bExp,bVexp}{bCheap,bVexp,bCheap,bExp,bVexp,bExp,bVexp}{bCheap,bVexp,bCheap,bExp,bVexp,bExp,bVexp}{bExp,bInf,bExp,bVexp,bInf,bVexp,bInf}
  \gridcell{\xe}{\rh}{4}{bMod,bMod,bVexp,bInf}{bMod,bMod,bVexp,bInf}{bMod,bMod,bVexp,bInf}{bExp,bVexp,bVexp,bInf}
  \node[rec] at (\xrec,{\rh-2*\sq+0.31}){Discrete equality / membership. All-pairs TT functions are very expensive and complete under SY only here; Spdz2k times them out.};
  \gridcell{\xa}{\rr}{3}{bMod,bMod,bMod}{bExp,bExp,bExp}{bExp,bExp,bExp}{bVexp,bVexp,bVexp}
  \gridcell{\xb}{\rr}{4}{bVexp,bVexp,bVexp,bVexp}{bVexp,bVexp,bVexp,bVexp}{bVexp,bVexp,bVexp,bVexp}{bInf,bInf,bInf,bInf}
  \gridcell{\xc}{\rr}{3}{bVexp,bVexp,bVexp}{bVexp,bVexp,bVexp}{bVexp,bVexp,bVexp}{bInf,bInf,bInf}
  \gridcell{\xd}{\rr}{7}{bCheap,bInf,bCheap,bExp,bInf,bExp,bInf}{bCheap,bInf,bCheap,bExp,bInf,bExp,bInf}{bCheap,bInf,bMod,bExp,bInf,bVexp,bInf}{bExp,bInf,bExp,bVexp,bInf,bVexp,bInf}
  \gridcell{\xe}{\rr}{4}{bMod,bMod,bExp,bInf}{bMod,bMod,bExp,bInf}{bMod,bMod,bExp,bInf}{bExp,bVexp,bInf,bInf}
  \node[rec] at (\xrec,{\rr-2*\sq+0.31}){Road-network distance (required for correctness). PTMP and PT very expensive; Spdz2k and the all-pairs TT functions time out.};
  \pgfmathsetmacro{\legy}{\rr-4*\sq-0.6}
  \node[leg, fill=bCheap] at (\xa,\legy){};\node[note,font=\scriptsize\sffamily,anchor=west] at ({\xa+0.3},\legy){cheap ($<1$\,s)};
  \node[leg, fill=bMod] at ({\xa+2.6},\legy){};\node[note,font=\scriptsize\sffamily,anchor=west] at ({\xa+2.9},\legy){moderate (1--10\,s)};
  \node[leg, fill=bExp] at ({\xa+5.6},\legy){};\node[note,font=\scriptsize\sffamily,anchor=west] at ({\xa+5.9},\legy){expensive (10--100\,s)};
  \node[leg, fill=bVexp] at ({\xa+8.9},\legy){};\node[note,font=\scriptsize\sffamily,anchor=west] at ({\xa+9.2},\legy){very expensive ($>100$\,s)};
  \node[leg, fill=bInf] at ({\xa+12.6},\legy){};\node[note,font=\scriptsize\sffamily,anchor=west] at ({\xa+12.9},\legy){timeout ($\geq$1800\,s)};
  \end{tikzpicture}}
  \caption{Per-function and per-protocol cost guideline. Rows are representations; columns are the five function classes. Each
    cell is a $4\times N$ grid whose rows are the MPC protocols, and whose columns
    are the class's functions. Every square is coloured based on 
    protocol's total execution time for that function and representation.}
  \label{fig:cost-guideline-protocols}
\end{figure*}
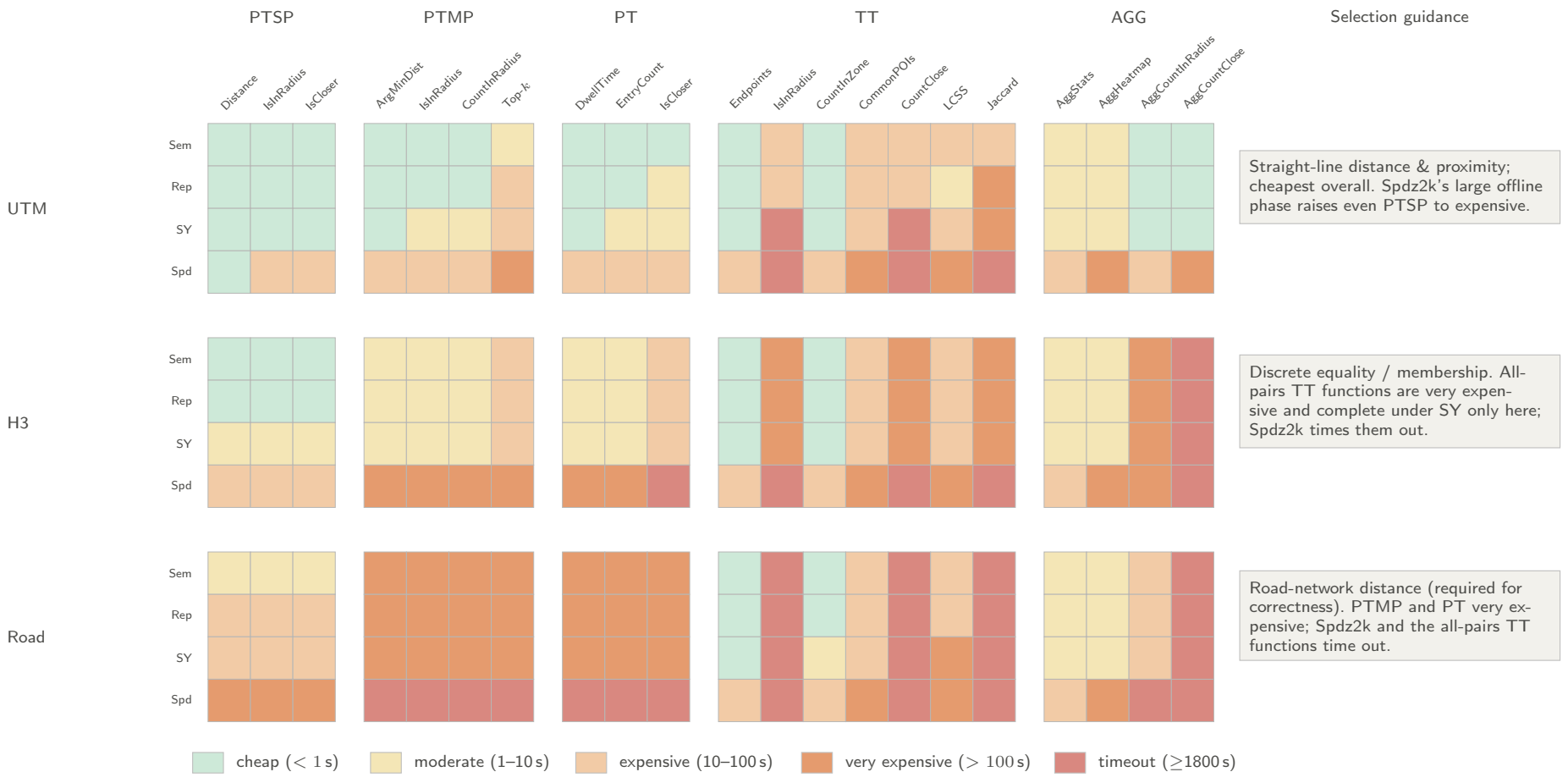

Our evaluation shows that trajectory representation defines both proximity
implementations and the dominant secure computation pattern, so representation
selection should reflect spatial semantics and deployment constraints.
Figure~\ref{fig:cost-guideline-protocols} consolidates this into a single
cost map: each row is a representation, each column block a function class,
and each cell colours the four protocols by cost band.

Planar coordinate systems such as UTM suit functions based on
geometric distance in coordinate space. Across PTSP, PTMP, and PT, UTM
achieves the lowest runtime and communication (Table~\ref{tab:bench_ptsp}),
making it suitable for latency-sensitive use cases: proximity alerts,
distance monitoring, relative proximity checks, or nearest resource
selection.

 H3 fits region-based and
equality-driven workloads: when the primitive reduces to cell equality or
membership, binary circuits on H3 deliver order-of-magnitude gains over
arithmetic implementations.
These
characteristics align with use cases such as geofencing, zone-transition
monitoring, and coarse trajectory matching. However, discretization
introduces quantization effects, and H3 shows higher divergence from actual
road-network distances than UTM (see Appendix~\ref{sec:appendix-accuracy}). Furthermore, proximity-query cost grows
quadratically with the hop radius $D$, making H3 more suitable for
small-radius queries.

\nm{Road-network representations are appropriate when
correctness depends on road-constrained semantics, such as navigation,
route overlap detection, or travel-distance-based matching. This accuracy
comes at substantial cost: it is the most expensive representation across
PTSP, PTMP, and PT, with communication reaching several GB. Across TT
functions, queries that compare discrete node or edge identifiers
(Endpoints, CountInZone, CommonPOIs) remain more
efficient, while TT primitives requiring continuous distance evaluations
incur significant overhead. Road network is therefore practical for edge-
or node-level TT queries on bounded subgraphs. In practice, they can be
combined in a coarse-to-fine pipeline that combines coarse grid-based
filtering or UTM-based refinement, with precise road-network evaluation on a
reduced set.}

\nm{MPC protocol choice should be driven by the optimization objective and made jointly with representation selection. \textcolor{black}{These performance advantages must also be considered together
with the deployment assumptions. In our two-owner setting, Rep3 and SY require
a third non-colluding compute party to maintain the three-party honest-majority
assumption. In a concrete vehicular deployment, this party could be operated
by an organizationally independent entity, such as a transport authority,
an independent infrastructure provider, or a separate cloud operator.
Non-collusion is therefore an explicit organizational assumption rather than
a cryptographically enforced property.} \rep{} minimizes communication, typically $1$--$2$ orders of magnitude below \semi{}. However, its higher round count makes it
slower on comparison-heavy functions. For malicious security, \sy{} offers a more practical trade-off than \spdz{}, significantly reducing communication and computation overheads. \spdz{} is practical only for lightweight functions on compact representations, as its MAC-authenticated offline phase often exceeds the total execution time of other protocols.
Finally, for equality- and comparison-driven functions, binary circuits (e.g., \semibin{} protocol) deliver order-of-magnitude gains over arithmetic protocols on H3 and Road networks. These results show that spatial representation and protocol choice should be
considered jointly for a given function and security model.}

\textcolor{black}{
The practical suitability of an MPC setting also depends on the organizational structure
of the application. Two-party protocols naturally fit bilateral interactions,
such as privacy-preserving route comparison between riders and
drivers~\cite{Hallgren2017PrivatePoolPR}. Other automotive services already
involve multiple independent actors, such as infrastructure operators and
service providers in EV charging~\cite{lauser2025oblivious}, or a platform
provider alongside riders and drivers in ride-sharing~\cite{Karmakar2024QuickPoolPR}.
Such settings can provide natural roles for multi-party MPC, although
organizational separation does not guarantee non-collusion; the
honest-majority protocols evaluated in PriVELA still assume that no two
computing parties collude.
The semi-honest versus malicious distinction addresses a separate deployment
question: whether active deviations by computing parties are considered.
Malicious security protects protocol execution within the supported corruption
threshold, at the additional cost measured in
Section~\ref{sec:protocol-comparison}, but does not ensure truthful trajectory
inputs. Input authenticity and endpoint integrity therefore remain
complementary deployment requirements outside the scope of PriVELA.}

\section{Conclusion}

We present \texttt{PriVELA}, a representation-aware benchmarking framework for analyzing the practicality of MPC in vehicular location analytics. Our evaluation shows that the choice of data representation determines the dominant secure computation pattern and is the primary driver of MPC overhead. We find that UTM-based representations enable efficient arithmetic computation and consistently achieve the lowest runtime and communication overhead. In contrast, H3 introduces comparison-heavy workloads whose cost grows rapidly with the radius parameter, while road-network representations are dominated by shortest-path computation, resulting in high baseline cost. Overall, our results highlight that practical MPC deployment in vehicular analytics requires aligning data representation with the underlying computation pattern and selecting MPC protocols accordingly.

\bibliographystyle{splncs04}
\bibliography{bibliography}

\appendix

\textcolor{black}{\section{Secure Computation Patterns and Implementation Details}
\label{sec:appendix-patterns}
This appendix summarizes the representation-specific computation patterns used
in PriVELA. Table~\ref{tab:circuit_structure} presents the dominant MPC
computation pattern for each benchmark function under UTM, H3, and Road. The \texttt{IsInRadius} implementations in
Appendix~\ref{sec:appendix-algorithms} illustrate representative
instances of these patterns; they are not common sub-protocols invoked
by all benchmark functions.
}

\newcommand{\carr}{%
  \ensuremath{\mathrel{\scalebox{0.62}[1]{$\rightarrow$}}}%
}

\begin{table*}[!htbp]
\centering
\caption{Dominant secure-computation patterns of the benchmarked functions.
For TT \textsc{IsInRadius} and \textsc{CountClose}, the listed pattern is
evaluated over all cross-trajectory sample pairs. \textsc{Jaccard} uses
representation-specific repeated matching: pairwise distance matching under
UTM, H3-based matching under H3, and repeated Dijkstra-based proximity
evaluation under Road.}
\label{tab:circuit_structure}

\scriptsize
\renewcommand{\arraystretch}{1.15}
\setlength{\extrarowheight}{0.5pt}
\setlength{\tabcolsep}{3pt}

\begin{tabularx}{\textwidth}{@{}
>{\raggedright\arraybackslash}p{2.35cm}
@{\hspace{8pt}}
>{\raggedright\arraybackslash}X
>{\raggedright\arraybackslash}X
>{\raggedright\arraybackslash}X
@{}}
\toprule
\textbf{Function} &
\textbf{UTM} &
\textbf{H3} &
\textbf{Road} \\
\midrule

\rowcolor{classblue}
\multicolumn{4}{@{}l}{\textbf{PTSP}} \\[0.1em]

Distance
  & SD
  & EQS\carr HOP
  & DJK\carr LUT \\

IsInRadius
  & SD\carr THR
  & EQS\carr EX
  & DJK\carr LUT\carr THR \\

IsCloser
  & $2$ SD\carr CMP
  & $2$ EQS\carr HOP\carr CMP
  & DJK\carr $2$ LUT\carr CMP \\

\addlinespace[0.2em]

\rowcolor{classblue}
\multicolumn{4}{@{}l}{\textbf{PTMP}} \\[0.1em]

ArgMinDist
  & $N$ SD\carr ARG
  & $N$ EQS\carr HOP\carr ARG
  & DJK\carr $N$ LUT\carr ARG \\

IsInRadius
  & $N$ SD\carr THR\carr EX
  & $N$ EQS\carr HOP\carr THR\carr EX
  & DJK\carr $N$ LUT\carr THR\carr EX \\

CountInRadius
  & $N$ SD\carr THR\carr SUM
  & $N$ EQS\carr HOP\carr THR\carr SUM
  & DJK\carr $N$ LUT\carr THR\carr SUM \\

Top-$k$
  & $N$ SD\carr $k$ ARG
  & $N$ EQS\carr HOP\carr $k$ ARG
  & DJK\carr $N$ LUT\carr $k$ ARG \\

\addlinespace[0.2em]

\rowcolor{classblue}
\multicolumn{4}{@{}l}{\textbf{PT}} \\[0.1em]

DwellTime
  & $N$ SD\carr THR\carr SEQ
  & $N$ EQS\carr HOP\carr THR\carr SEQ
  & DJK\carr $N$ LUT\carr THR\carr SEQ \\

EntryCount
  & $N$ SD\carr THR\carr SUM
  & $N$ EQS\carr HOP\carr THR\carr SUM
  & DJK\carr $N$ LUT\carr THR\carr SUM \\

IsCloser
  & $2N$ SD\carr $2$ ARG\carr CMP
  & $2N$ EQS\carr HOP\carr $2$ ARG\carr CMP
  & DJK\carr $2N$ LUT\carr $2$ ARG\carr CMP \\

\addlinespace[0.2em]

\rowcolor{classblue}
\multicolumn{4}{@{}l}{\textbf{TT}} \\[0.1em]

Endpoints
  & coordinate EQ
  & cell EQ
  & vertex EQ \\

IsInRadius
  & SD\carr THR\carr EX
  & EQS\carr HOP\carr THR\carr EX
  & APSP\carr THR\carr EX \\

CountInZone
  & SD\carr THR\carr EX\carr SUM
  & EQS\carr EX\carr SUM
  & EQS\carr EX\carr SUM \\

CommonPOIs
  & SD\carr THR\carr EX\carr SUM
  & cell EQS\carr EX\carr SUM
  & road-ID EQS\carr EX\carr SUM \\

CountClose
  & SD\carr THR\carr SUM
  & EQS\carr HOP\carr THR\carr SUM
  & APSP\carr THR\carr SUM \\

LCSS
  & SD\carr THR\carr DP
  & cell EQ\carr DP
  & road-ID EQ\carr DP \\

Jaccard
  & SD\carr THR\carr EX\carr SUM\carr DIV
  & EQS\carr EX\carr SUM\carr THR
  & \makecell[l]{DJK\carr LUT\carr THR\carr EX\\
                  \carr SUM\carr DIV} \\

\addlinespace[0.25em]

\rowcolor{classblue}
\multicolumn{4}{@{}l}{\textbf{AGG}} \\[0.15em]

AggStats
  & \multicolumn{3}{l}{
      \textit{All representations:}\;
      $N$ SQ\carr SUM;\quad $N$ CMP\carr $2$ ARG
    } \\[0.15em]

AggHeatmap
  & \multicolumn{3}{l}{
      \textit{All representations:}\;
      $N{\cdot}C$ ADD
    } \\[0.2em]

AggCountInRadius
  & $(N{-}1)$ SD\carr THR\carr SUM
  & $(N{-}1)$ EQS\carr HOP\carr THR\carr SUM
  & DJK\carr $(N{-}1)$ LUT\carr THR\carr SUM \\[0.2em]

AggCountClose
  & $\binom{N}{2}$ SD\carr THR\carr SUM
  & $\binom{N}{2}$ EQS\carr HOP\carr THR\carr SUM
  & $\binom{N}{2}$ APSP\carr THR\carr SUM \\

\bottomrule
\end{tabularx}

\vspace{3pt}
\begin{minipage}{\textwidth}
\footnotesize
\textit{Notation.}
SD: squared-distance arithmetic; SQ: secure squaring; EQ: direct equality;
EQS: equality scan; HOP: H3 hop-distance recovery; THR: threshold comparison;
CMP: distance comparison; DJK: shuffled Dijkstra; LUT: oblivious
secret-index lookup; APSP: oblivious lookup in a precomputed all-pairs
shortest-path matrix; ARG: secure extremum selection; EX: existence/OR
reduction; SUM: counting reduction; SEQ: stateful sequential scan;
DP: dynamic programming; DIV: fixed-point division; ADD: secure addition.
Here, $N$ denotes the relevant input size (candidate count, trajectory
length, or number of owners), and $C$ the number of heatmap cells.
\textsc{AggStats} and \textsc{AggHeatmap} are representation-independent
because their representation-specific features are derived locally before MPC,
yielding the same MPC circuit across UTM, H3, and Road.
\end{minipage}

\end{table*}

\section{Representative Implementations}
\label{sec:appendix-algorithms}

We present example pseudocode for MPC implementations of IsInRadius for the three spatial representations:

\paragraph{UTM.}
Parties provide secret-shared planar coordinates $\langle x_A, y_A \rangle$ and $\langle x_B, y_B \rangle$.  
The threshold is public as $R^2$, avoiding secure square-root computation.  
The protocol computes squared Euclidean distance followed by a secure comparison.

\begin{algorithm}
\caption{Secure IsInRadius: UTM}
\label{algutm}
\begin{algorithmic}
\Require Secret-shared coordinates $[x_A],[y_A]$ from Party~$A$;
         $[x_B],[y_B]$ from Party~$B$; public threshold~$R^2$
\Ensure Revealed Boolean $b$: $b=1$ iff Euclidean distance $\leq R$
\State $[\Delta x] \gets [x_A] - [x_B]$
       \Comment{Local subtraction}
\State $[\Delta y] \gets [y_A] - [y_B]$
       \Comment{Local subtraction}
\State $[d^2] \gets [\Delta x] \cdot [\Delta x]
                   + [\Delta y] \cdot [\Delta y]$
       \Comment{2 secure multiplications + local addition}
\State $[b] \gets [d^2] \leq R^2$
       \Comment{Secure comparison}
\State \Return $\text{reveal}([b])$
\end{algorithmic}
\end{algorithm}

\paragraph{H3.}
Party~$A$ provides a zero-padded H3 disk $[c_1],\dots,[c_M]$, and Party~$B$ a cell $[c_B]$.  
Padding to $M=331$ ensures a constant circuit. Membership is computed via masked parallel equality checks, aggregated by summation.

\begin{algorithm}
\caption{Secure IsInRadius: H3}
\label{algh3}
\begin{algorithmic}[1]
\Require Secret-shared H3 disk cells $[c_1],\dots,[c_M]$ and valid length $[K]$ from Party~$A$; secret cell $[c_B]$ from Party~$B$
\Ensure Revealed Boolean $b$: $b=1$ iff $c_B$ lies within $D$ hexagonal hops of $c_A$
\For{$j = 1$ to $M$ \textbf{in parallel}}
    \State $[m_j] \gets ([c_B] = [c_j]) \cdot (j < [K])$
\EndFor
\State $[b] \gets \left(\sum_{j=1}^{M} [m_j]\right) > 0$
\State \Return $\text{reveal}([b])$
\end{algorithmic}
\end{algorithm}

\paragraph{Road Network.}
MPC Dijkstra computes shortest-path distance on a graph bounded by
$n_{\max}$. Before the computation, the graph is randomly permuted in both
dimensions using a secret permutation $\pi$. The permuted source index is
revealed, while the target remains represented as a secret-shared one-hot
vector. During Dijkstra, the selected current-node index is revealed only in
the permuted domain. Since this index is then public, the corresponding row
of the secret-shared permuted adjacency matrix can be accessed directly;
all entries in that row are scanned, while the distance and visited values
remain secret-shared. Thus, the implementation reveals the traversal sequence
in the permuted domain, but not its direct mapping to the original node
identifiers.

\begin{algorithm}
\caption{Secure IsInRadius: Road Network
         (Dijkstra with Secure Shuffle)}
\label{algroad}
\begin{algorithmic}[1]
\Require Secret node indices $[v_A],[v_B]$; public adjacency matrix
         $\mathbf{W}$; node count $n$; threshold $R$; bound $n_{\max}$
\Ensure Revealed Boolean $b$

\Statex \textit{Phase 1: Secret graph permutation}
\State $\pi \gets \textsc{SecureShuffle}(n_{\max})$
\State $[\mathbf{W}'] \gets \textsc{Permute}(\mathbf{W},\pi,\pi)$

\Statex \textit{Phase 2: Node mapping}
\State $s \gets \text{reveal}(\pi([v_A]))$
\State $[\sigma_B'] \gets
       \textsc{Permute}(\textsc{Demux}([v_B]),\pi)$

\Statex \textit{Phase 3: MPC Dijkstra}
\State Initialize $[\mathbf{d}]$ with $[\mathbf{d}[s]]=0$ and all other
       entries set to $\infty$
\State $[\mathbf{vis}] \gets \mathbf{0}$

\For{$t=1$ to $n_{\max}$}
    \State $\text{cur} \gets
       \text{reveal}\!\left(
       \arg\min_i \{
          [\mathbf{d}[i]] :
          [\mathbf{vis}[i]]=0
       \}\right)$
    \State $[\mathbf{vis}[\text{cur}]] \gets 1$
    \For{$j=1$ to $n_{\max}$}
        \State $[\widetilde d_j]
          \gets [\mathbf{d}[\text{cur}]]
                +[\mathbf{W}'[\text{cur},j]]$
        \State $[u_j] \gets
          (1-[\mathbf{vis}[j]])
          \land
          ([\widetilde d_j] < [\mathbf{d}[j]])$
        \State $[\mathbf{d}[j]]
          \gets \textsc{Select}
          ([u_j],[\widetilde d_j],[\mathbf{d}[j]])$
    \EndFor
\EndFor

\Statex \textit{Phase 4: Distance extraction}
\State $[d_B] \gets
       \textsc{ObliviousSelect}([\mathbf{d}],[\sigma_B'])$
\State $[b] \gets [d_B]\leq R$
\State \Return $\text{reveal}([b])$

\end{algorithmic}
\end{algorithm}

\section{Sensitivity of Proximity Queries to Representation Choice}
\label{sec:divergence}
\label{sec:appendix-accuracy}

\nm{To illustrate how representation choice affects function's result, in this case study, we analyze differences in the proximity verdicts of  \textsc{IsInRadius} function  (discussed in Section \ref{sec:representations})
for the same pair of locations.}
We evaluate all 5{,}600 sampled
trajectory pairs under UTM Euclidean distance, H3 grid distance
(resolution~8), and road-network shortest-path distance for
$R \in \{100, 250, 500, 1{,}000, 2{,}000, 5{,}000\}$\,m.

Table~\ref{tab:verdict-divergence} (left columns) reports pairs where UTM classifies a pair as ``within $R$'' while the road network does not. At $R=500$\,m, 1{,}151 of 2{,}097 UTM-positive pairs (54.9\%) receive the opposite verdict. This reflects the difference between the metrics: Euclidean distance measures straight-line proximity, while road-network distance captures traversable paths, where nearby points may be separated by barriers. The divergence rate decreases with radius, from 62.0\% at $R=100$\,m to 18.1\% at $R=5{,}000$\,m. H3 shows higher divergence (right columns): at $R=500$\,m ($k=2$), 72.1\% of H3-positive pairs receive the opposite road-network verdict, as each hop spans ${\approx}461$\,m and covers a larger area than the corresponding Euclidean radius. UTM--H3 divergence is one-directional: no pairs show UTM ``within $R$'' and H3 ``not within,'' since $k=\lceil R/461 \rceil$ covers at least the Euclidean ball of radius $R$. In contrast, the reverse is common: at $R=100$\,m, 75.0\% of H3-positive pairs are UTM-negative.

\begin{table}[t]
\centering
\caption{Verdict divergence between representations and road-network distance
($R$: proximity radius in meters; $k = \lceil R / 461 \rceil$: H3 hop threshold, edge length ${\approx}\,461$\,m).
Each cell reports the count of pairs classified ``within'' by the representation but ``not within'' by the road network, and the share of  representation's positive verdicts.}
\label{tab:verdict-divergence}
\small
\setlength{\tabcolsep}{8pt}
\begin{tabular}{r r | r r | r r}
\toprule
\multicolumn{2}{c|}{\textbf{Parameters}} & \multicolumn{2}{c|}{\textbf{UTM+ / Road$-$}} & \multicolumn{2}{c}{\textbf{H3+ / Road$-$}} \\
\cmidrule(lr){1-2} \cmidrule(lr){3-4} \cmidrule(lr){5-6}
$R$ (m) & $k$ & Count & \% of UTM+ & Count & \% of H3+ \\
\midrule
100     & 1  & 435     & 62.0 & 2{,}536 & 90.3 \\
250     & 1  & 699     & 58.8 & 2{,}302 & 81.9 \\
500     & 2  & 1{,}151 & 54.9 & 2{,}439 & 72.1 \\
1{,}000 & 3  & 1{,}070 & 38.3 & 1{,}983 & 53.5 \\
2{,}000 & 5  & 1{,}388 & 39.7 & 2{,}054 & 49.3 \\
5{,}000 & 11 & 761     & 18.1 & 1{,}286 & 27.2 \\
\bottomrule
\end{tabular}
\end{table}

\section{PriVELA Code and Design Overview}
\label{sec:appendix-artifact}

The \texttt{PriVELA} code is
available at
\url{https://github.com/nergiz-ue/PriVELA}.
The framework provides a unified interface for executing location functions
across UTM, H3, and road-network representations and multiple MPC protocols,
either locally or on distributed machines. Results are validated against
plaintext implementations and recorded together with online/offline time and
communication. New functions can be added by providing the corresponding
MP-SPDZ program, registering its inputs and supported protocols, and supplying
a plaintext reference implementation.

\end{document}